\documentclass[12pt]{article}
\usepackage[compress]{cite}
\usepackage{latexsym}
\usepackage{amsmath,amsfonts}
\usepackage{times}
\allowdisplaybreaks[4]
\numberwithin{equation}{section} 

\def\be{\begin{equation}}
\def\ee{\end{equation}}
\def\beq{\begin{eqnarray}}
\def\eeq{\end{eqnarray}}
\def\beqq{\begin{eqnarray*}}
\def\eeqq{\end{eqnarray*}}

\newcommand{\rf}[1]{(\ref{#1})}

\newcommand{\Ro}{\mathbb{R}}

\def\(A)dSsm{{\scriptscriptstyle (A)dS}}
\def\E(A)dSsm{{\scriptscriptstyle E(A)dS}}
\def\AdSsm{{\scriptscriptstyle AdS}}
\def\EAdSsm{{\scriptscriptstyle EAdS}}

\def\shrmsm{{\rm \scriptscriptstyle sh}}
\def\wrrmsm{{\rm \scriptscriptstyle wr}}
\def\flatrmsm{{\rm \scriptscriptstyle flat}}

\def\Ermsm{{\scriptscriptstyle \rm E}}
\def\Lrmsm{{\scriptscriptstyle \rm L}}

\def\Trmsm{{\scriptscriptstyle \rm T}}

\def\Trmsm{{\rm \scriptscriptstyle T}}
\def\YTrmsm{{\scriptscriptstyle \rm YT}}

\def\emrmsm{{\scriptscriptstyle \rm em}}

\def\abf{{\bf a}}
\def\bbf{{\bf b}}

\def\Phibf{{\boldsymbol{\Phi}}}

\def\AAc{{\cal A}}
\def\BB{{\cal B}}
\def\CC{{\cal C}}
\def\DD{{\cal D}}

\def\MM{{\cal M}}
\def\NN{{\cal N}}

\def\VV{{\cal V}}
\def\SSc{{\cal S}}
\def\XX{{\cal X}}
\def\YY{{\cal Y}}

\def\fb{\bar{f}}

\def\alphab{{\bar{\alpha}}}

\def\upsilonb{\bar{\upsilon}}
\def\zetab{{\bar{\zeta}}}

\def\Ah{{\hat{A}}}
\def\Bh{{\hat{B}}}
\def\Ch{{\hat{C}}}
\def\Eh{{\hat{E}}}

\def\Ih{{\hat{I}}}
\def\Jh{{\hat{J}}}
\def\Kh{{\hat{K}}}
\def\Lh{{\hat{L}}}

\def\Arm{{\rm A}}
\def\Brm{{\rm B}}
\def\Mrm{{\rm M}}
\def\Prm{{\rm P}}
\def\Krm{{\rm K}}
\def\Drm{{\rm D}}
\def\Jrm{{\rm J}}
\def\Vrm{{\rm V}}
\def\Xrm{{\rm X}}
\def\Yrm{{\rm Y}}

\def\xrm{{\rm x}}
\def\zrm{{\rm z}}

\def\lcrm{{\rm lc}}

\def\extrm{{\rm ext}}
\def\Brm{{\rm B}}

\def\shrm{{\rm sh}}

\def\half{\frac{1}{2}}
\def\noinbf#1{\noindent{\bf #1}}
\def\oplsm{{\scriptscriptstyle \oplus}}
\def\ominsm{{\scriptscriptstyle \ominus}}

\begin{document}

\begin{flushright}
FIAN-TD-2026-23 \hspace{2cm} {}~  \\
arXiv: yymm.nnnnn V1 [hep-th]  \\
\hspace{3.8cm}  {}~
\end{flushright}

\vspace{1cm}

\begin{center}

{\Large \bf Generic light-cone gauge approach in $(A)dS$}

\vspace{2.5cm}

R.R. Metsaev%
\footnote{ E-mail: metsaev@lpi.ru
}

\vspace{1cm}

{\it Department of Theoretical Physics, Lebedev Physical Institute, \\
  Leninsky prospect 53, Moscow 119991, Russia }

\vspace{3.5cm}

{\bf Abstract}

\end{center}

A general light-cone gauge formulation for fields having arbitrary masses and symmetry types and propagating in $(A)dS$ space of arbitrary dimension is developed.
We start with a generic light-cone gauge formulation of $(A)dS$ symmetries on the surface of initial data of fields. The generic formulation is used to develop a Lagrangian formulation by using shifted and warped parametrizations of $(A)dS$ space. The warped parametrization of $(A)dS_{d+1}$ space is realized as a warped product of $(A)dS_2$ and $E(A)dS_{d-1}$. A light-cone gauge Lagrangian and a realization of $(A)dS$ symmetries for the fields under consideration are obtained. In our formulation, manifestly realized $so(d-1)$ symmetries of the Lagrangian match those of fields in flat space. As an illustration, we use our approach to study totally symmetric massless, massive, and partially-massless fields having arbitrary integer spin and a continuous-spin field.

\newpage
\renewcommand{\thefootnote}{\arabic{footnote}}
\setcounter{footnote}{0}

\section{  Introduction }

The light-cone gauge approach \cite{Dirac:1949cp} despite its Lorentz non-covariance turns out to be one of the most powerful and effective methods for studying quantum gauge field theory and string theory. For example we can mention application of light-cone gauge approach for studying world-sheet string theory \cite{Goddard:1973qh} and string field theory \cite{Kaku:1974zz,Green:1984fu}. This approach turns out to be helpful for derivation of a Lorentz covariant BRST formulation of string field theory \cite{Siegel:1986zi,Hata:1985zu}.
We also note the interesting use of light-cone gauge methods in higher-spin field theory \cite{Bengtsson:1983pd} and string bit models \cite{Thorn:2019dnr}.

In Refs.\cite{Metsaev:1999ui,Metsaev:2003cu}, we developed a light-cone gauge formulation for free fields propagating in $AdS$ space by using the Poincar\'e parametrization of $AdS$. In a light-cone frame, the manifest symmetries of $AdS_{d+1}$ space in the Poincar\'e parametrization are described by $so(d-2)$ algebra. Recall that in flat space $R^{d,1}$ the manifest symmetries of the standard light-cone gauge approach are described by the $so(d-1)$ algebra.  One of our main aims in this paper is to develop a light-cone gauge approach in $AdS_{d+1}$ space in which the symmetries of $so(d-1)$ algebra are realized manifestly.
There is a hint that such a formulation is achievable. Namely, let us refer to the kernel of a mass-like term entering a light-cone gauge Lagrangian as the AdS mass operator. This operator admits a representation in terms of spin operators that satisfy a set of algebraic relations, which we refer to as defining equations.  These equations turn out to be manifestly $so(d-1)$ covariant. This implies that manifestly $so(d-2)$ covariant form of the light-cone gauge formalism in Refs.\cite{Metsaev:1999ui,Metsaev:2003cu} is not an inherent feature of the formalism but is related to the use of Poincar\'e parametrization of $AdS_{d+1}$ space. In this paper we show that the use of a parametrization of $AdS_{d+1}$ realized as warped product of $AdS_2$ and $EAdS_{d-1}$ allows us to develop a $so(d-1)$ symmetric light-cone gauge formulation (warped light-cone gauge formulation). As  a remark, we note the interesting use of $AdS_2$ warped parametrization of $AdS_5$ space in string theory in Ref.\cite{Giombi:2017cqn}.

Though our main interests are related to $AdS_{d+1}$ space we noticed that our $so(d-1)$ symmetric light-cone approach admits a straightforward generalization to $dS_{d+1}$ space too. In this case, we use  a parametrization of $dS_{d+1}$ realized as a warped product of $dS_2$ and $S^{d-1}$. Our approach allows us to treat $AdS_{d+1}$ and $dS_{d+1}$ space on an equal footing. For both these spaces, the light-cone gauge approach is manifestly $so(d-1)$ covariant. In our approach, the Hamiltonian operator is realized as a light-cone gauge generator of the $(A)dS$ algebra and reduces to the light-cone time-shift Killing vector on the space of solutions

When dealing with the warped light-cone gauge formulation, we found another parametrization of $(A)dS_{d+1}$ space, referred to as the shifted parametrization, which also admits a manifestly $so(d-1)$ covariant  light-cone gauge formulation (shifted light-cone formulation). Moreover, on the surface of initial data, the shifted light-cone gauge formulation for $AdS_{d+1}$ and $dS_{d+1}$ spaces exhibits the manifest symmetries of the respective $so(d-1,1)$ and $so(d)$ algebras. Such a framework on the surface of initial data we refer to as the generic light-cone formulation. All other light-cone gauge formulations can be obtained from the generic light-cone formulation by a suitable choice of the Hamiltonian,  the light-cone time, and the parametrization of spatial coordinates. Therefore, we consider the generic light-cone gauge formulation as our main result.

The paper is organized as follows. In Sec.~\ref{sec-02}, we present our main results on the generic light-cone gauge approach by describing the general realization of the $(A)dS_{d+1}$ algebra generators.
In Sec.~\ref{sec-03}, we apply our generic formulation to the description of a Lagrangian formulation for fields in $(A)dS_{d+1}$  space taken in the shifted and warped parametrizations of $(A)dS_{d+1}$. In Secs.\ref{sec-04}-\ref{sec-06}, we describe our solution for spin operators of massless, massive, partially-massless and continuous-spin fields.
In Sec.~\ref{sec-07}, we establish an interrelation of our generic approach with the Poincar\'e patch light-cone gauge approach. Also we present a version of the light-cone gauge formulation based on a $R^{1,1}$ shifted parametrization of $AdS_{d+1}$. Our Conclusions are in Sec.\ref{sec-08}. 
In Apps.~\ref{app-notation}, \ref{alg-d-oper}, we describe our notation and conventions.
In App.~\ref{cov-constr}, we briefly review deriving the generic and shifted light-cone gauge formulations by using covariant constraints. Helpful tables are collected in App.~\ref{sec-tables}.

\section{\large Generic light-cone gauge formulation in $(A)dS_{d+1}$} \label{sec-02}

\noinbf{Fields in $(A)dS_{d+1}$}. We start with the notation for the fields and coordinates involved in our generic light-cone gauge approach. We prefer to use an index-free presentation and therefore we collect all bosonic fields into a generating field $\Phi$,
\be \label{04122026-man-01}
\Phi = \Phi(x^+,\YY^-,\YY^\Ih,\SSc)\,,
\ee
where $x^+$ stands for the light-cone time, while the remaining variables in  \rf{04122026-man-01} are as follows:

\noinbf{i)} $\YY^-$ stands for a light-cone spatial coordinate in the minus direction, while $\YY^\Ih$ are embedding coordinates used for the description of the $E(A)dS_{d-1}$ space, where $EAdS_{d-1}$ is the hyperboloid $H_{d-1}$, while $EdS_{d-1}$ is the sphere $S^{d-1}$. The embedding coordinates are subject to the constraint
{\small
\be
\label{04122026-man-05}  \YY^\Ih \YY^\Jh = \rho^{-1}\,,  \quad \rho = \epsilon R^{-2}\,, \quad \qquad \Ih,\Jh = \bullet, 1,2,\ldots, d-1
\ee
}
\!where $R>0$ is the radius of $E(A)dS_{d-1}$. For $\epsilon$ and the remaining conventions, see \rf{17122026-man02-01},\rf{17122026-man02-03}.

\noinbf{ii)} $\SSc$ in \rf{04122026-man-01} stands for a set of variables describing the spin d.o.f of fields in an index-free way. Fields depending on the
space-time coordinates $x^+$, $\YY^-$, $\YY^\Ih$ are obtained by expanding generating field $\Phi$ \rf{04122026-man-01} in $\SSc$. Choosing suitable variables $\SSc$, we  can describe massless, massive, partially-massless AdS fields and continuous-spin AdS field in an index-free way. Our general formulation in this section is valid for all these fields with an arbitrary type of symmetry. An explicit choice of the variables $\SSc$ will be given below when discussing totally symmetric fields.

For $EAdS_{d-1}$ and $EdS_{d-1}$ spaces, constraint \rf{04122026-man-05} is invariant with respect to $so(d-1,1)$ and $so(d)$ algebras, respectively. We use the terminology of $E(A)dS_{d-1}$ algebra defined as
{\small
\be
\label{04122026-man-07}    (E)AdS_{d-1}\hbox{ algebra}:= so(d-1,1) \ \hbox{for} \ EAdS_{d-1}\,, \qquad E(A)dS_{d-1}\hbox{ algebra}:= so(d) \ \hbox{for} \ EdS_{d-1}\,.
\ee

\noinbf{Light-cone frame of $(A)dS_{d+1}$ symmetries}. Relativistic symmetries of $AdS_{d+1}$ and $dS_{d+1}$ spaces are described by algebras $so(d,2)$ and $so(d+1,1)$, respectively. We use the terminology of $(A)dS_{d+1}$ algebra defined by the relations
{\small
\be
\label{04122026-man-15}  (A)dS_{d+1}\hbox{ algebra}:= so(d,2) \quad \hbox{for} \ AdS_{d+1}\,, \qquad
(A)dS_{d+1}\hbox{ algebra}:= so(d+1,1) \quad \hbox{for} \ dS_{d+1}\,. \qquad
\ee
}
Commutators of $(A)dS_{d+1}$ algebra generators, denoted by $J^{\Ah\Bh}$, where $J^{\Ah\Bh} = - J^{\Bh\Ah}$, are given by
{\small
\be
\label{04122026-man-20}  [J^{\Ah\Bh},J^{\Ch\Eh}] = \eta^{\Bh\Ch} J^{\Ah\Eh} + 3 \ \hbox{terms}\,,\hspace{1cm}  \Ah,\Bh,\Ch,\Eh = \bullet,0,1,2,\ldots, d\,,
\ee
}
\!where conventions for $\eta^{\Ah\Bh}$ are fixed in \rf{17122026-man02-01}, \rf{17122026-man02-03}.
Upon passing to the light-cone frame, the indices $\Ah,\Bh,\Ch,\Eh$ take the values $+,-,\bullet,1,\ldots,d-1$, while the generators $J^{\Ah\Bh}$ are represented as
\be
\label{04122026-man-25}  J^{\Ah\Bh} = J^{+-}, J^{\Ih\Jh}, J^{+\Ih}, J^{-\Ih}\,,\hspace{1cm} \Ih,\Jh = \bullet, 1,2,\ldots, d-1\,.
\ee
Using \rf{04122026-man-25} and \rf{17122026-man02-05},  one can straightforwardly obtain the light-cone form of the commutators of the $(A)dS_{d+1}$ algebra. Elements $J^{\Ih\Jh}$ \rf{04122026-man-25} are generators of $E(A)dS_{d-1}$ algebra.

\noinbf{Generic light-cone gauge formulation}. Our main aim is to find a realization of $(A)dS_{d+1}$ algebra generators on the space of $\Phi$ \rf{04122026-man-01}. At this point we restrict our attention to the realization of generators at the light-cone time $x^+=0$.
Using the notation $J_0^{\Ah\Bh}=J^{\Ah\Bh}|_{x^+=0}$, we find
{\small
\beq
\label{04122026-man-30}  && \hspace{-0.8cm} J_0^{+-} = - N_{\YY^-}\,,\qquad J_0^{\Ih\Jh} = \YY^\Ih \DD^\Jh - \YY^\Jh \DD^\Ih + \MM^{\Ih\Jh}\,,
\nonumber\\
&& \hspace{-0.8cm} J_0^{+\Ih} = - \YY^\Ih \partial_{\YY^-}\,,
\nonumber\\
&& \hspace{-0.8cm}  J_0^{-\Ih}  =  \YY^- \DD^\Ih  - \frac{1}{2\partial_{\YY^-}} \YY^\Ih \Bigl( \CC_2  - \DD^2   -  \frac{\rho}{2} \MM^2 + \rho N_{\YY^-}(N_{\YY^-}+ d) \Bigr) +  \frac{1}{\partial_{\YY^-}}(\MM^{\Ih\Jh}\DD^\Jh + \BB^\Ih)\,.\qquad
\eeq
}
We now explain the quantities and notation we use in \rf{04122026-man-30}.\\
\noinbf{i)} Concerning $\partial_{\YY^-}$ and $N_{\YY^-}$, we note that, throughout the paper, for any quantity $\XX$, we use the notation
\beq
\label{04122026-man-35}  \partial_\XX : = \partial/\partial \XX\,, \qquad N_\XX : = \XX\partial_\XX\,.
\eeq
\noinbf{ii)} $\DD^\Ih$ is the tangential covariant derivative, $\YY^\Ih\DD^\Ih=0$, on surface \rf{04122026-man-05}, whose connection preserves the $\YY$-transversality constraint for fields; we also use $\DD^2:=\DD^\Ih\DD^\Ih$. For instance, for a vector field, this constraint takes the form $\YY^\Ih \Phi^\Ih = 0$. Commutators for $\DD^\Ih$ are given in App.~\ref{alg-d-oper}. Note that $[\DD^\Ih,\YY^-]=0$.

\noinbf{iii)} $\MM^{\Ih\Jh}$ and $\BB^\Ih$ are embedding-space spin operators acting on  variables $\SSc$ \rf{04122026-man-01} as differential operators. These operators satisfy the $\YY$-transversality constraint
\be
\label{04122026-man-40} \YY^\Jh \MM^{\Ih\Jh} =0\,, \qquad \YY^\Ih \BB^\Ih =0\,,
\ee
and the following {\bf basic equations}:
{\small
\beq
\label{04122026-man-46} && [\BB^\Ih,\BB^\Jh] = \Bigl(\CC_2 - \frac{\rho}{2}\big(\MM^2 +
d^2-3d+4 \big) \Bigr) \MM^{\Ih\Jh} + \rho (\MM^3)^{[\Ih|\Jh]}\,,
\\
\label{04122026-man-45} && [\MM^{\Ih\Jh},\BB^\Kh] =\theta^{\Jh\Kh} \BB^\Ih - \theta^{\Ih\Kh} \BB^\Jh\,, \hspace{1cm}  [\MM^{\Ih\Jh},\MM^{\Kh\Lh}] =\theta^{\Jh\Kh} \MM^{\Ih\Lh} + 3 \ \hbox{terms}\,,
\eeq
}
\!where $\CC_2$ in \rf{04122026-man-30} and \rf{04122026-man-46} stands for an eigenvalue of the 2nd-order Casimir operator of $(A)dS_{d+1}$ algebra, $\hat{\CC}_2 := \frac{\rho}{2}J^{\Ah\Bh}J^{\Ah\Bh}$; we also use the notation
{\small
\be
\label{04122026-man-48} \theta^{\Ih\Jh} : = \eta^{\Ih\Jh} - \rho \YY^\Ih \YY^\Jh\,,
\quad \MM^2:= \MM^{\Ih\Jh} \MM^{\Ih\Jh}\,, \quad (\MM^3)^{[\Ih|\Jh]} = \half \MM^{\Ih\Kh} \MM^{\Kh\Lh} \MM^{\Lh\Jh} - (\Ih\leftrightarrow \Jh)\,.
\ee
}
\vspace{-7pt}
\!In view of constraints \rf{04122026-man-40}, the covariant derivative $\DD^\Ih$ and the spin operators are non-commuting,
\be
\label{04122026-man-50} [\DD^\Kh,\MM^{\Ih\Jh}] = - \rho \YY^\Ih \MM^{\Kh\Jh} -\rho \YY^\Jh \MM^{\Ih\Kh}\,,\qquad [\DD^\Kh,\BB^\Ih] = - \rho \YY^\Ih \BB^\Kh\,.
\ee
\noinbf{Field-theoretical realization of $(A)dS_{d+1}$ algebra generators}, denoted as $G_{\rm f.t.}$, can be presented in a manifestly symmetric form with respect to $E(A)dS_{d-1}$ algebra,
\beq
\label{04122026-man-70} && G_{\rm f.t.} = \int d\YY^- d^d \VV\, (\partial_{\YY^-} \Phi_0)^\dagger G_0 \Phi_0\,, \qquad d^d \VV = 2R\delta(\YY^\Ih\YY^\Ih - \rho^{-1})d^d \YY\,,
\eeq
where $G_0$ stands for the differential operators given in \rf{04122026-man-30}. The transformation of the field $\delta_G\Phi_0 = G_0\Phi_0$ can then be realized as the equal-time commutator $\delta_G \Phi_0 = [\Phi_0,G_{\rm f.t.}]$, where
\vspace{-7pt}
\be
{} [\Phi_0(\YY_1),\Phi_0(\YY_2)]= - \frac{\Omega_1}{2\partial_{\YY_1^-}} \delta(\YY_1^-,\YY_2^-) \delta^{d-1}(\YY_1,\YY_2)\,,\qquad \Omega:=\YY^\bullet/R.
\ee
\noinbf{Summary}. From the presentation above we see that, within the generic light-cone gauge approach, we do not address the following important issues: 1) the definition of the Hamiltonian and hence the light-cone time $x^+$; 2) the definition of a parametrization of $(A)dS_{d+1}$ space. These issues are addressed within the Lagrangian light-cone gauge approach in Sec.\ref{sec-03}. Let us finish the section with the following remarks.\\
\noinbf{i)} The expression for $J_0^{-\Ih}$ in \rf{04122026-man-30} and equations \rf{04122026-man-46} are cornerstones of our approach, while the relations given in \rf{04122026-man-30}-\rf{04122026-man-50} constitute the content of our generic light-cone gauge formulation.\\
\noinbf{ii)} The generators $J_0^{\Ah\Bh}$ satisfy commutators of the $(A)dS_{d+1}$ algebra, as it  should be, and  manifestly respect the symmetries of $E(A)dS_{d-1}$ algebra.
Finding generators $J_0^{\Ah\Bh}$ \rf{04122026-man-30} which are manifestly covariant with respect to $E(A)dS_{d-1}$ algebra is one of the main results in this paper.\\
\noinbf{iii)} Usually, it is finding the generators $J_0^{-\Ih}$ and solving the equations for the spin operator $\BB^\Ih$ that present a difficulty in a light-cone gauge approach. In \rf{04122026-man-30}, we provide a closed expression for the generators $J_0^{-\Ih}$ in terms of spin operators $\MM^{\Ih\Jh}$ and $\BB^\Ih$. Knowing the spin operators $\MM^{\Ih\Jh}$ and $\BB^\Ih$ allows us to uniquely determine the operator $J_0^{-\Ih}$. The spin operator $\MM^{\Ih\Jh}$ is determined by the representation theory of the $E(A)dS_{d-1}$ algebra, whereas the operator $\BB^\Ih$ is fixed by equations \rf{04122026-man-46}. This is to say that the problem of finding the explicit form of  $\BB^\Ih$ reduces to the problem of solving  equations \rf{04122026-man-46}.\\
\noinbf{iv}) $\CC_2$ is the (A)dS counterpart of the mass-squared operator for fields in flat space.  $\CC_2$ commutes with all coordinates, derivatives and the spin operators $\BB^\Ih$ and $\MM^{\Ih\Jh}$.\\
\noinbf{v)} The light-cone gauge realization of the 4th-order Casimir operator of the $AdS_{d+1}$ algebra in Ref.\cite{Metsaev:2019opn} is extended simply to the case of $(A)dS_{d+1}$ and represented in terms of the embedding spin operators as
\vspace{-5pt}
\be
\label{04122026-man-65}  \CC_4 = \BB^\Ih \BB^\Ih - \half \Big(\CC_2 - \frac{\rho}{4} \big(\MM^2 + d^2-3d+4\big)\Big)\MM^2 + \frac{\rho}{4} \MM^{\Ih\Jh} \MM^{\Jh\Kh} \MM^{\Kh\Lh} \MM^{\Lh\Ih}\,.\qquad
\ee

\section{ \large Lagrangian light-cone gauge approach for $(A)dS_2$ shifted and warped parametrizations of $(A)dS_{d+1}$ } \label{sec-03}

\noinbf{Lorentz algebra frame}. Our consideration can be made more transparent by using the $so(d,1)$ Lorentz algebra frame for $(A)dS_{d+1}$ algebra \rf{04122026-man-20}. Namely, upon passing to the Lorentz algebra frame, generators $J^{\Ah\Bh}$ and non-zero values of $\eta^{\Ah\Bh}$ \rf{04122026-man-20} are represented as
\be
\label{06122026-man-04}  J^{\Ah\Bh} = P^A\,, J^{AB}\,, \qquad P^A:= R^{-1} J^{\bullet A}\,, \hspace{1cm} A,B = 0,1,2,\ldots, d\,,
\ee
while the commutators \rf{04122026-man-20} take the form
{\small
\be \label{06122026-man-09}
[P^A,P^B] = - \rho J^{AB} \,, \quad [J^{AB},P^C] = \eta^{BC} P^A - \eta^{AC}P^B\,,\qquad
 [J^{AB},J^{CE}] = \eta^{BC}J^{AE} + 3 \ \hbox{terms}\,.
\ee
}
The generators $J^{AB}$ span the $so(d,1)$ Lorentz algebra of $(A)dS_{d+1}$ space, while $P^A$ are translation generators, which are non-commuting in $(A)dS_{d+1}$ space. Adaptation to the light-cone frame implies the use of the decomposition for $\eta^{AB}$ given in \rf{17122026-man02-05} and
the following decomposition for the generators:
\beq
\label{06122026-man-14} && P^A\,,\, J^{AB} = P^I\,,\,P^+\,,\,P^-\,,\, J^{+-},\, J^{IJ},\, J^{+I},\, J^{-I}\,,\hspace{1cm} I,J = 1,2,\ldots, d-1\,.
\eeq
Using \rf{06122026-man-09} and \rf{17122026-man02-05}, we can get the explicit form of commutators in \rf{06122026-man-14}.

\noinbf{Shifted and warped parametrizations of $(A)dS_{d+1}$}. Both parametrizations are described by two light-cone coordinates $x^+$, $x^-$, where $x^+$ stands for the light-cone time, and by coordinates $x^I$ in the transverse directions, $I=1,\ldots,d-1$. The parametrizations are given by
\beq
\label{06122026-man-19} \hspace{-3cm} \hbox{\bf\small shifted:} &&  ds_{\(A)dSsm_{d+1}}^2 = \Omega^2 ds_{\(A)dSsm_2\,,\,\shrmsm}^2 + ds_{\E(A)dSsm_{d-1}}^2\,,
\nonumber\\
&& \hspace{2cm} ds_{\(A)dSsm_2\,,\,\shrmsm}^2 = \frac{2}{\Omega} dx^+ \big(dx^- + \frac{\rho}{\Omega^2} x^- x^I dx^I\big) + \frac{\rho}{\Omega^2} x^- x^- dx^+ dx^+\,,
\nonumber\\
\hspace{-3cm} \hbox{\bf \small warped:} &&  ds_{\(A)dSsm_{d+1}}^2 = \Omega^2 ds_{\(A)dSsm_2}^2 + ds_{\E(A)dSsm_{d-1}}^2\,,
\nonumber\\
&& \hspace{2.5cm} ds_{\(A)dSsm_2}^2 = 2dx^+ dx^- + \rho x^- x^- dx^+ dx^+\,,
\eeq
where the line element of $E(A)dS_{d-1}$ space, denoted as $ds_{\E(A)dSsm_{d-1}}^2$, takes the same form for both parametrizations. This line element and the remaining notation are given by
\be
\label{06122026-man-23} ds_{\E(A)dSsm_{d-1}}^2  = \big(\delta^{IJ} + \frac{\rho x^I x^J}{\Omega^2}\big) dx^I dx^J \,, \qquad  \Omega:= (1 - \rho x^I x^I)^{1/2}\,,\quad \rho = \epsilon R^{-2}\,,
\ee
where $\epsilon$ is defined in \rf{17122026-man02-01}. Note that the line element $ds_{\(A)dSsm_2}^2$ describes $(A)dS_2$, while $ds_{\(A)dSsm_2,\,\shrm}^2$ does not. Making the shift $x^-\rightarrow \Omega x^-$ in the line element $ds_{\(A)dSsm_2,\,\shrm}^2$, we get $ds_{\(A)dSsm_2}^2$. Hence, we see that, in the warped parametrization, $(A)dS_{d+1}$ space is realized as a warped product of $(A)dS_2$ and $E(A)dS_{d-1}$.

We then note the following easily visible symmetries of the shifted and warped parametrizations: 1) invariance under the shift transformation $\delta x^+ = a$ denoted as $P^-$ symmetry; 2) invariance under the transformation $\delta x^+ = \alpha x^+$, $\delta x^- = -\alpha x^-$ denoted as the $J^{+-}$ symmetry; 3) invariance under transformations $\delta x^I = \omega^{IJ} x^J$, $\omega^{IJ} = - \omega^{JI}$ denoted as $J^{IJ}$ symmetry or $so(d-1)$ algebra symmetry.

\noinbf{Light-cone gauge action}. The light-cone gauge action for the generating field $\Phi:=\Phi(x^+,x^-,x^I,\SSc)$ we find takes the following form:
\be
\label{06122026-man-25} S = \int dx^+ dx^- dV_{\E(A)dSsm_{d-1}} (\partial_{x^-}\Phi)^\dagger \big( P^- - \partial_{x^+}\big) \Phi\,,
\qquad\quad  dV_{\E(A)dSsm_{d-1}} = \Omega^{-1} d^{d-1}x\,, \qquad
\ee
where $\Omega$ is defined in \rf{06122026-man-23}, while the light-cone Hamiltonian operator $P^-$ may be found in Tables I,II. In Table I, $P^-$ is given in terms of the intrinsic coordinates $x^+$, $x^-$, $x^I$, constraint-free embedding spin operators $\MM^{IJ}$, $\BB^I$, and derivatives $\DD^I$, while in Table II, $P^-$ is presented in terms of intrinsic coordinates $x^+$, $x^-$, $x^I$, the flat-frame spin operators $M^{IJ}$, $B^I$, and flat-index $so(d-1)$ algebra covariant derivative $D^I$. The representation in Table I is more convenient for linking our Lagrangian formulation with the generic light-cone gauge approach, while the representation in Table II is more convenient for studying the flat space limit of our approach.

\noinbf{Realization of relativistic symmetries}. Relativistic symmetries of fields in $(A)dS_{d+1}$ space are described by $(A)dS_{d+1}$ algebra \rf{04122026-man-20}. Parameterizations \rf{06122026-man-19} are not manifestly symmetric with respect to $(A)dS_{d+1}$ algebra. Besides this, as usual, the use of the light-cone gauge also spoils the manifest realization of relativistic symmetries. Therefore, in order to maintain the relativistic symmetries in our approach, we have to provide a realization for $(A)dS_{d+1}$ algebra generators in terms of our light-cone gauge fields. Using the notation $G_{\rm f.t.}$ for the field-theoretical realization of $(A)dS_{d+1}$ algebra generators, we obtain
\be
\label{06122026-man-27}  G_{\rm f.t.} = \int dx^- dV_{\E(A)dSsm_{d-1}} (\partial_{x^-}\Phi)^\dagger G \Phi\,,
\ee
where $dV_{\E(A)dSsm_{d-1}}$ is defined in \rf{06122026-man-23}, while $G$ stands for the realization of the generators of $(A)dS_{d+1}$ algebra in terms of differential operators acting on the generating field $\Phi$. Expressions for $G$ may be found in Tables I,II. We verify that action \rf{06122026-man-25} is invariant under $(A)dS_{d+1}$ algebra light-cone gauge transformations given by $\delta_G \Phi = G\Phi$. Also, by using the equations of motion, we verify that charges \rf{06122026-man-27} are conserved.

The relations for the action, charges, and generators in Tables I,II constitute the content of our light-cone gauge Lagrangian formulation for fields in $(A)dS_{d+1}$ space in the shifted and warped parametrizations.

\noinbf{Flat space limit}.  For transparency, we use the notation $M_\flatrmsm^{IJ}$, $M_\flatrmsm^I$ for the flat space counterparts of our spin operators $M^{IJ}$, $B^I$ in Table II. As noted, manifest symmetries of our Lagrangian light-cone gauge approach in $(A)dS_{d+1}$ space are governed by  $so(d-1)$ algebra. In flat space $\Ro^{d,1}$, manifest symmetries of the light-cone gauge approach are also governed by $so(d-1)$ algebra. This suggests the relation $M^{IJ} = M_\flatrmsm^{IJ}$ for arbitrary $R$, while in the flat space limit $R\rightarrow \infty$ we note the relations  $\CC_2 \rightarrow m^2$, $B^I \rightarrow M_\flatrmsm^I$, where $m$ is a mass parameter of a field in flat space. Using these relations, we verify that, in the flat space limit, our light-cone gauge generators of $(A)dS_{d+1}$ algebra tend to the ones of the Poincar\'e  $iso(d,1)$ algebra.

\noinbf{Interrelations between generic and Lagrangian formulations}. The remaining part in this section is devoted to deriving the above-described Lagrangian formulation by using the generic formulation in Sec.~\ref{sec-02}. This part is technical and can therefore be omitted by the reader.

To pass from the generic approach to the Lagrangian approach, we should choose the Hamiltonian and the corresponding light-cone time. Also though our action does not require knowing the parametrization of $(A)dS_{d+1}$, we prefer to identify an explicit form of the parametrization we deal with.  We  proceed with the choice of the Hamiltonian, the light-cone time, and the identification of parametrization of $(A)dS_{d+1}$ space.

\noinbf{Choice of Hamiltonian and the light-cone time}. Motivated by experience in flat space, we impose the following requirements to fix the light-cone Hamiltonian $H_\lcrm$:\\
1) $H_\lcrm$ is realized as one of the generators \rf{04122026-man-30}.\\
2) $H_\lcrm$ satisfies the commutators $[J_0^{+-}, H_\lcrm] = - H_\lcrm$ and $[J_0^{IJ}, H_\lcrm]=0$,  where $J_0^{+-}$ is the generator of the $so(1,1)$ algebra \rf{04122026-man-30}, while $J_0^{IJ}$ are the generators of $so(d-1)$ algebra which is a subalgebra of $E(A)dS_{d-1}$ algebra spanned by  $J^{\Ih\Jh} = \{J^{IJ},J^{\bullet I}\}$;\\
3) In the flat space limit, $R\rightarrow \infty$, $H_\lcrm$ reduces to the standard flat space light-cone gauge Hamiltonian.

From these requirements, the Hamiltonian is fixed uniquely by the generator $J^{-\Ih}$ with $\Ih=\bullet$,
\be
\label{06122026-man-30}  H_\lcrm = \frac{1}{R} J^{\bullet -} \quad \Longleftrightarrow \quad  H_\lcrm = P^-\,,
\ee
where we use the notation in \rf{06122026-man-04}. Therefore our choice of $H_\lcrm$ leads us to a formulation in which manifest symmetries of $E(A)dS_{d-1}$ algebra are reduced to the manifest symmetries of $so(d-1)$ subalgebra.

After the choice of the Hamiltonian, the light-cone time $x^+$ is fixed by postulating the equations of motion  $(\partial_{x^+} - P^-)\Phi=0$. In turn, this allows us to find the dependence of the generators on the light-cone time $x^+$ by using the standard relations
\be
\label{06122026-man-35}  G = e^{x^+ P^-} G_0 e^{-x^+P^-}\,,\qquad P^- := \frac{1}{R}\,J^{\bullet-}_0\,,
\ee
where $G_0$ are given in \rf{04122026-man-30} and $G$ stands for generators for arbitrary $x^+$. From \rf{06122026-man-35}, we find
{\small
\beq
\label{06122026-man-38} && P^- = P_0^-\,, \hspace{1cm}  J^{-I} = J^{-I}_0\,, \hspace{1cm}  J^{IJ} = J^{IJ}_0\,,
\nonumber\\
&& P^I = P^I_0 - \rho x^+ J^{-I}\,, \hspace{1.3cm}  P^+ = P^+_0 +  \rho x^+ J^{+-}_0 +\frac{\rho}{2} x^+ x^+P^-\,,
\nonumber\\
&& J^{+-} = J^{+-}_0 + x^+P^-\,, \hspace{1cm} J^{+I} = J^{+I}_0 + x^+ P^I_0 - \frac{\rho}{2}  x^+ x^+ J^{-I}\,.
\eeq
}
Also, after the choice of the Hamiltonian, we can fix the action uniquely by requiring: 1) the equations of motion obtained from the action take the form $(\partial_{x^+} - P^-)\Phi=0$; 2) the action is  invariant under $(A)dS_{d+1}$ algebra symmetries given by $\delta_G \Phi = G\Phi$. All in all, we verified that these two requirements are satisfied.

\noinbf{Finding explicit expressions for generators and identification of parametrization of  $(A)dS_{d+1}$}.  The method for identifying a parametrization of $(A)dS_{d+1}$ is simple. On the space of solutions of the equations of motion $(\partial_{x^+} - P^-)\Phi=0$, light-cone gauge generators \rf{06122026-man-38} allow us to find the Killing vectors and hence the parametrization of $(A)dS_{d+1}$ space. We proceed in two steps.

\noinbf{Step 1}. We borrow generators $G_0$ \rf{06122026-man-38} from generic formulation \rf{04122026-man-30} and, recalling that $\YY^\Ih = \{\YY^\bullet,\YY^I\}$, we solve the constraint $\YY^\Ih \YY^\Ih = \rho^{-1}$ by defining  intrinsic coordinates $x^I$ as
\be
\label{06122026-man-55}  \YY^I = x^I\,, \qquad \frac{1}{R}\YY^\bullet = \Omega\,, \quad  \hbox{for shifted and warped}\,,
\ee
where $\Omega$ is defined in \rf{06122026-man-23}, while an intrinsic coordinate $x^-$ is defined as
\be
\label{06122026-man-56} \YY^- = x^-\,,\quad  \hbox{for shifted}; \qquad\qquad  \YY^- = \Omega x^-\,, \quad  \hbox{for warped}
\ee
In view of the appearance of $x^I$ in the warped $\YY^-$, one needs to be careful with derivative $\DD^\Ih$  \rf{04122026-man-30} when passing from the coordinates $\YY^-$, $\YY^\Ih$  to the intrinsic coordinates $x^-$, $x^I$. Note that, in \rf{04122026-man-30}, we use $[\DD^\Ih,\YY^-]=0$. To this end, in place of $\DD^\Ih$ \rf{04122026-man-30}, let us use the notation $\DD_\shrmsm^\Ih$ and $\DD_\wrrmsm^\Ih$ corresponding to the shifted and warped cases.
Recalling then the decompositions $\DD_{\shrmsm,\wrrmsm}^\Ih= \{\DD_{\shrmsm,\wrrmsm}^I,\DD_{\shrmsm,\wrrmsm}^\bullet\}$ and $\MM^{\Ih\Jh}= \{\MM^{IJ},\MM^{\bullet I}\}$,  $\BB^\Ih = \{\BB^I,\BB^\bullet\}$,  we eliminate the derivative $\DD_{\shrmsm,\wrrmsm}^\bullet$ by using the constraint $\YY^\Ih \DD_{\shrmsm,\wrrmsm}^\Ih=0$ and the spin operators $\MM^{\bullet I}$, $\BB^\bullet$ by using constraints \rf{04122026-man-40} as follows,
{\small
\beq
\label{06122026-man-60} && \hspace{-1.5cm} \DD_\shrmsm^I  =  \DD^I\,,\qquad  \frac{1}{R}\, \DD_\shrmsm^\bullet = - \frac{\rho}{\Omega} x^J \DD^J\,,\hspace{5.2cm} \hbox{for shifted};
\nonumber\\
&&  \hspace{-1.5cm} \DD_\wrrmsm^I  =  \DD^I + \rho x^I N_{x^-}\,,\qquad \frac{1}{R}\DD_\wrrmsm^\bullet =  - \frac{\rho}{\Omega} x^J \DD^J - \frac{\rho^2}{\Omega} x^Ix^I  N_{x^-}\,, \hspace{1cm} \hbox{for warped};
\nonumber\\
&&  \hspace{-1.5cm} \frac{1}{R}\, \BB^\bullet = - \frac{\rho}{\Omega} x^J \BB^J\,,\qquad \frac{1}{R}\, \MM^{\bullet I} =  \frac{\rho}{\Omega} x^J \MM^{IJ}\,, \hspace{2cm} \hbox{for shifted and warped};\qquad
\eeq
}
where $\DD^I$ depends on $x^I$ and $\partial_{x^I}$ and  takes the same form for both parametrizations (for explicit relations, see App.~\ref{alg-d-oper}). Using \rf{06122026-man-38}, \rf{06122026-man-60}, we obtain the generators $G$ expressed in terms of the intrinsic coordinates $x^+$, $x^-$, $x^I$, the derivative $\DD^I$, and spin operators $\MM^{IJ}$, $\BB^I$. These generators are given in Table I.

We also find it convenient to use the flat-index $so(d-1)$ covariant derivative $D^I$ and the flat-frame spin operators $M^{IJ}$, $B^I$ in place of $\DD^I$ and $\MM^{IJ}$, $\BB^I$. These two bases of derivatives and spin operators are explicitly related as
\be
\label{06122026-man-65} \DD^I = e^{IJ} D^J\,,\quad  \MM^{IJ} = e^{IK}e^{JL} M^{KL}\,, \quad \BB^I = e^{IJ} B^J\,, \hspace{1cm} \hbox{for shifted and warped};\qquad
\ee
where $D^I$ and $e^{IJ}$ may be found in App.~\ref{alg-d-oper}.  Using \rf{06122026-man-65} in Table I, we are led to  Table II.

\noinbf{Step 2}.  Using Table II, we now find the Killing vectors. Namely, let the Killing vector $\xi^G:= \xi^{G M}\partial_{x^M}$ be associated with the light-cone gauge generator $G$ in Table II. We then find $\xi^G$ by using the relation
\be
\label{06122026-man-70}  \xi^G  = G\big|_{ P^- \rightarrow  \partial_{x^+},\,\, M^{IJ}=0, B^I =0}\,.
\ee
In other words, the Killing vectors $\xi^G$ are obtained from the light-cone generators $G$ in Table II by making the replacement $P^-\rightarrow \partial_{x^+}$ and by switching off the spin operators $M^{IJ}$, $B^I$.

Thus, on the one hand, we obtain the Killing vectors by using the light-cone approach and relation \rf{06122026-man-70}. On the other hand, we compute the Killing vectors for shifted and warped parametrizations of $(A)dS_{d+1}$ space by using the standard technique and present them in Table III. Then, using intrinsic coordinates \rf{06122026-man-55} and \rf{06122026-man-56} in \rf{06122026-man-70}, we find that such $\xi^G$ coincide with the Killing vectors for the respective shifted and warped parametrizations of $(A)dS_{d+1}$ space in Table III.

\newpage

{\small
\noinbf{Table I}. Light-cone gauge generators $G$ of $(A)dS_{d+1}$ algebra \rf{06122026-man-14} expressed in terms of intrinsic coordinates $x^+$, $x^-$, $x^I$, constraint-free derivative $\DD^I$, and spin operators $\MM^{IJ}$, $\BB^I$. Commutators for $G$ are obtained by using \rf{06122026-man-09} and \rf{17122026-man02-05}.
\begin{center}
\begin{tabular}{|l|l|l|}
\hline &&
\\[-2mm]
$G$  $\hspace{-0.3cm}$ & \hbox{$(A)dS_2$ Shifted parametrization of $(A)dS_{d+1}$}  &  \hbox{ $(A)dS_2$  warped parametrization of $(A)dS_{d+1}$}
\\[2mm]
\hline &&
\\[-2mm]
$P^+$ & $\Omega \partial_{x^-} - \rho x^+ N_{x^-} + \frac{\rho}{2} x^+ x^+ P^-$ & $ \partial_{x^-} - \rho x^+ N_{x^-} + \frac{\rho}{2} x^+ x^+ P^-$
\\[3mm]
\hline &&
\\[-2mm]
$P^I$  & $ \Omega g_{IJ}^{\vphantom{5pt}} \DD^J + \frac{\rho}{\Omega}x^J \MM^{IJ}   - \rho x^+ J^{-I} $  & $  \Omega g_{IJ}^{\vphantom{5pt}}\DD^J + \frac{\rho}{\Omega}x^I N_{x^-} + \frac{\rho}{\Omega}x^J \MM^{IJ}   - \rho x^+ J^{-I}    $
\\[3mm]
\hline &&
\\[-2mm]
$J^{+-} $  & $ - N_{x^-} + x^+ P^- $ &  $ - N_{x^-} + x^+ P^- $
\\[1mm]
\hline &&
\\[-2mm]
$J^{+I}$  & $- x^I \partial_{x^-} + x^+ P^I +  \frac{\rho}{2} x^+ x^+ J^{-I}$ & $- \frac{1}{\Omega} x^I \partial_{x^-} + x^+ P^I + \frac{\rho}{2} x^+ x^+ J^{-I}$
\\[2mm]
\hline &&
\\[-2mm]
$J^{IJ}$  & $ x^I \DD^J - x^J \DD^I + \MM^{IJ}$ & $ x^I \DD^J - x^J \DD^I + \MM^{IJ}$
\\[2mm]
\hline &&
\\[-3mm]
$P^-$ & $\frac{\Omega}{2\partial_{x^-}} \big( \CC_2  - \Box_\extrm -  \frac{\rho}{2} \MM^2 \big)$  & $\frac{\Omega^2}{2\partial_{x^-}} \big( \CC_2  - \Box_\extrm -  \frac{\rho}{2} \MM^2 \big) $
\\[5mm]
& $+ \frac{\rho}{\Omega\partial_{x^-}} x^I(\MM^{IJ}\DD^J + \BB^I\big)$  & $+ \frac{\rho}{\partial_{x-}} x^I \big(\MM^{IJ}\DD^J + \BB^I\big)$
\\[2mm]
\hline
& \multicolumn{2}{|c|}{}
\\[-1mm]
& \multicolumn{2}{|l|}{    $ x^- g_{IJ}^{\vphantom{5pt}} \DD^J - \frac{1}{\Omega} x^I P^-  +  \frac{1}{\partial_{x^-}} g_{IJ}^{\vphantom{5pt}} \big( \MM^{JK} g_{KL}^{\vphantom{5pt}}\DD^L + \BB^J \big) $    \hspace{2cm}{}~   \hbox{for shifted}}
\\[3mm]
\cline{2-3}
$J^{-I}$ & \multicolumn{2}{|c|}{}
\\[-3mm]
& \multicolumn{2}{|l|}{ $   x^- \big(\Omega g_{IJ}^{\vphantom{5pt}}\DD^J +  \frac{\rho}{\Omega} x^I N_{x^-} \big) - \frac{1}{\Omega} x^I P^- $   \hspace{1.5cm}{}~   }
\\
& \multicolumn{2}{|c|}{}
\\[-1mm]
& \multicolumn{2}{|l|}{ $ +  \frac{\Omega}{\partial_{x^-}} g_{IJ}^{\vphantom{5pt}} \big(\MM^{JK}g_{KL}^{\vphantom{5pt}}\DD^L + \BB^J  + \frac{\rho}{\Omega^2} \MM^{JK} x^K N_{x^-} \big) $  \hspace{2.5cm}  \hbox{for warped} }
\\[2mm]
\hline
\multicolumn{3}{|c|}{}
\\
\multicolumn{3}{|l|}{ $ \hspace{2cm} \begin{array}{l}
\Box_\extrm  : = \Box_\Ermsm   - \frac{2\rho}{\Omega^2} (N_{x^-}+1)x^I\DD^I - \rho N_{x^-}(N_{x^-}+ d)\,,  \hspace{1cm}  \hbox{for shifted}
\\
[9pt]
\Box_\extrm  : = \Box_\Ermsm  - \frac{2\rho}{\Omega^2} x^I \DD^I - \frac{\rho}{\Omega^2}  N_{x^-}(N_{x^-}+1) \hspace{2.7cm} \hbox{for warped} \end{array} $      }
\\[-4mm]
\multicolumn{3}{|c|}{}
\\[2mm]
\cline{1-3}
\multicolumn{3}{|c|}{}
\\
\multicolumn{3}{|l|}{ $ \hspace{2cm}
\begin{array}{l}
N_{x^-}:=x^-\partial_{x^-}\,,\qquad \Omega=(1-\rho x^Ix^I)^{1/2}\,, \qquad \Box_\Ermsm = \DD^I \DD^I +  \frac{\rho}{\Omega}x^I\DD^I \frac{1}{\Omega} x^J\DD^J\,, \qquad
\\[7pt]
\hbox{\bf Basic equations for spin operators}
\\[8pt]
{} [\BB^I,\BB^J] = \Bigl(\CC_2 - \frac{\rho}{2}\big(\MM^2 +
d^2-3d+4 \big) \Bigr) \MM^{IJ} + \rho (\MM^3)^{[I|J]}\,,
\\[8pt]
{} [\MM^{IJ},\MM^{KL}] = g^{JK} \MM^{IL} + 3 \ \hbox{terms}\,,\qquad [\MM^{IJ},\BB^K] = g^{JK} \BB^I - g^{IK} \BB^J\,,
\\[8pt]
{} (\MM^3)^{[I|J]} := \half \MM^{IK_1} g_{K_1K_2}^{\vphantom{5pt}} \MM^{K_2K_3} g_{K_3K_4}^{\vphantom{5pt}} \MM^{K_4J} - (I\leftrightarrow J)\,,
\\[8pt]
{} \MM^2 := g_{IJ}^{\vphantom{5pt}} g_{KL}^{\vphantom{5pt}} \MM^{IK} \MM^{JL}\,,\quad g_{IJ} := \eta^{IJ} + \frac{\rho}{\Omega^2} x^I x^J\,, \quad g^{IJ} := \eta^{IJ} - \rho x^I x^J\,.
\\[-5pt]
\phantom{m}
\end{array} $}
\\
\hline
\end{tabular}
\end{center}
}

\newpage

{\small
\noinbf {\bf Table II}.  Light-cone gauge generators of $(A)dS_{d+1}$ algebra expressed in terms of intrinsic coordinates $x^+$, $x^-$, $x^I$,  flat-index covariant derivative $D^I$ with $so(d-1)$ algebra connection on $E(A)dS_{d-1}$, and flat-frame spin operators $B^I$, $M^{IJ}$. We also present basic equations for spin operators $B^I$, $M^{IJ}$.
\vspace{-10pt}
\begin{center}
\begin{tabular}{|l|l|l|}
\hline &&
\\[-2mm]
$G$ $\hspace{-0.3cm}$ & \hbox{  $(A)dS_2$ shifted parametrization of $(A)dS_{d+1}$}  &  \hbox{ $(A)dS_{d+1}$ warped parametrization of $(A)dS_{d+1}$}
\\[2mm]
\hline &&
\\[-2mm]
$P^+$ & $\Omega \partial_{x^-} - \rho x^+ N_{x^-} + \frac{\rho}{2} x^+ x^+ P^-$ & $ \partial_{x^-} - \rho x^+ N_{x^-} + \frac{\rho}{2} x^+ x^+ P^-$
\\[3mm]
\hline &&
\\[-2mm]
$P^I$  & $ \Omega e_I{}^J D^J + \rho x^J M^{IJ}   - \rho x^+ J^{-I} $  & $  \Omega e_I{}^J D^J + \frac{\rho}{\Omega}x^I N_{x^-} + \rho x^J M^{IJ}   - \rho x^+ J^{-I}    $
\\[3mm]
\hline &&
\\[-2mm]
$J^{+-} $  & $ - N_{x^-} + x^+ P^- $ &  $ - N_{x^-} + x^+ P^- $
\\[1mm]
\hline &&
\\[-2mm]
$J^{+I}$  & $- x^I \partial_{x^-} + x^+ P^I +  \frac{\rho}{2} x^+ x^+ J^{-I}$ & $- \frac{1}{\Omega} x^I \partial_{x^-} + x^+ P^I + \frac{\rho}{2} x^+ x^+ J^{-I}$
\\[2mm]
\hline &&
\\[-2mm]
$J^{IJ}$  & $ x^I \partial_{x^J} - x^J \partial_{x^I} + M^{IJ}$ & $  x^I \partial_{x^J} - x^J \partial_{x^I} + M^{IJ} $
\\[2mm]
\hline &&
\\[-3mm]
$P^-$ & $\frac{\Omega}{2\partial_{x^-}} \big( \CC_2  - \Box_\extrm -  \frac{\rho}{2} M^2 \big)$  & $\frac{\Omega^2}{2\partial_{x^-}} \big( \CC_2  - \Box_\extrm -  \frac{\rho}{2} M^2 \big) $
\\[5mm]
& $+ \frac{\rho}{\partial_{x^-}} x^I(M^{IJ}D^J + B^I\big)$  & $+ \frac{\rho \Omega}{\partial_{x-}} x^I \big(M^{IJ}D^J + B^I\big)$
\\[2mm]
\hline
& \multicolumn{2}{|c|}{}
\\[-1mm]
& \multicolumn{2}{|l|}{    $ x^- e_I{}^J D^J - \frac{1}{\Omega} x^I P^-  +  \frac{1}{\partial_{x^-}} e_I{}^J \big( M^{JK} D^K + B^J \big) $    \hspace{1.5cm}{}~   \hbox{for shifted}}
\\[3mm]
\cline{2-3}
$J^{-I}$ & \multicolumn{2}{|c|}{}
\\[-3mm]
& \multicolumn{2}{|l|}{ $   x^- \big(\Omega e_I{}^J D^J + \frac{\rho}{\Omega}  x^I N_{x^-}\big) - \frac{1}{\Omega} x^I P^-
$   \hspace{1.5cm}{}~   }
\\
& \multicolumn{2}{|c|}{}
\\[-1mm]
& \multicolumn{2}{|l|}{ $ +\,\,  \frac{\Omega}{\partial_{x^-}} e_I{}^J \big(M^{JK}D^K + B^J + \frac{\rho}{\Omega} x^K M^{IK} N_{x^-})   $  \hspace{2.5cm}  \hbox{for warped} }
\\[2mm]
\hline
\multicolumn{3}{|c|}{}
\\
\multicolumn{3}{|l|}{ $ \hspace{1cm} \begin{array}{l} \Box_\extrm: = \Box_\Ermsm   - \frac{2\rho}{\Omega} (N_{x^-}+1) x^I D^I - \rho N_{x^-}(N_{x^-}+ d)\,, \hspace{1cm}  \hbox{for shifted}
\\
[9pt]
\Box_\extrm: = \Box_\Ermsm  - \frac{2\rho}{\Omega} x^I D^I - \frac{\rho}{\Omega^2}  N_{x^-}(N_{x^-}+1)\,, \hspace{2.4cm} \hbox{for warped} \end{array}  $      }
\\[-4mm]
\multicolumn{3}{|c|}{}
\\[2mm]
\cline{1-3}
\multicolumn{3}{|c|}{}
\\
\multicolumn{3}{|l|}{ $ \hspace{1cm}
\begin{array}{l}
N_{x^-}:=x^-\partial_{x^-}\,,\qquad \Omega=(1-\rho x^Ix^I)^{1/2}\,, \quad
e_I{}^J  = \eta^{IJ}+ \frac{\rho}{\Omega(1+\Omega)} x^I x^J\,,
\\[8pt]
\Box_\Ermsm = D^I D^I + \frac{(2-d)\rho x^I}{1+\Omega}D^I\,,\quad  D^I = \partial_{x^I} - \frac{\rho}{1+\Omega} x^I x^J\partial_{x^J} - \frac{\rho}{1+\Omega} x^J M^{IJ}\,,
\\[7pt]
\hbox{\bf Basic equations for spin operators}
\\[8pt]
{} [B^I,B^J] = \Bigl(\CC_2 - \frac{\rho}{2}\big(M^2 +
d^2-3d+4 \big) \Bigr) M^{IJ} + \rho (M^3)^{[I|J]}\,,
\\[8pt]
{} [M^{IJ},B^K] = \eta^{JK} B^I - \eta^{IK} B^J\,, \qquad [M^{IJ},M^{KL}] = \eta^{JK} M^{IL} + 3 \ \hbox{terms}\,,
\\[8pt]
{} M^2:= M^{IJ}M^{IJ}\,, \quad (M^3)^{[I|J]} := \half M^{IK}M^{KL} M^{LJ} - (I\leftrightarrow J)\,.
\\[-5pt]
\phantom{m}
\end{array} $}
\\
\hline
\end{tabular}
\end{center}
}

\section{ \large Totally symmetric massless fields } \label{sec-04}

Massless higher-spin fields in flat and (A)dS spaces have attracted interest for a long period of time. Vasiliev equations for higher-spin massless fields in AdS were proposed in  Refs.\cite{Vasiliev:1990en,Vasiliev:2003ev}.
Recent investigations on this topic can be found, e.g., in Refs.\cite{Didenko:2025xca,Faliakhov:2026yum,Korybut:2025vdn,Batyaev:2026aaw,Gelfond:2025alv, Didenko:2023txr,Didenko:2021vdb,Serrani:2026azw,Skvortsov:2026ofl,Cho:2026mjp, Boulanger:2026wle,Pan:2026rzy,Povarnin:2026vdw}.
Application of the metric-like BRST approach to massless AdS fields may be found, e.g., in Refs.\cite{Bengtsson:1990un,Buchbinder:2001bs,Metsaev:2026tym}, while ambient-space BRST calculus was studied in Refs.\cite{Alkalaev:2009vm,Bekaert:2023uve}.
Approaches to interacting light-cone gauge fields propagating in $AdS_4$ were investigated in Refs.\cite{Metsaev:2018xip,Kozaki:2025jrj,Kozaki:2026rdc}.  The investigations of AdS/CFT duality within the framework of light-cone gauge approach may be found, e.g., in Refs.\cite{Skvortsov:2018uru,deMelloKoch:2024juz,deMelloKoch:2026csf,
deMelloKoch:2024aqh,Mitra:2025vtd}. Extensions of Vasiliev equations to $dS_4$ are considered in Refs.\cite{Lang:2026inn,Gelfond:2026hrq} (see also discussions on higher spin $dS_4$ fields in Refs.\cite{Anninos:2025mje,Anninos:2026hia}). An interesting study of higher-spin symmetries via a brane theory may be found in Ref.\cite{Tran:2026dvc}, while an investigation of amplitudes in AdS may be found in Ref.\cite{Malherbe:2025qex}.

We now proceed with the discussion of a solution for the spin operators within the generic light-cone gauge approach, and we show how this solution is represented in terms of the spin operators entering the Lagrangian formulation with the shifted and warped parametrization of $(A)dS_{d+1}$.

\subsection{\large Solution for spin operators}

\noinbf{Field content}. To discuss a bosonic massless field in the generic approach we use the spin variables $\SSc = \AAc^\Ih$, where oscillators $\AAc^\Ih$ are $\YY$-transversal, $\YY^\Ih \AAc^\Ih=0$. Expansion of $\Phi=\Phi(x^+,\YY^-,\YY^\Ih, \AAc^\Ih)$ in $\AAc^\Ih$ then takes the form
{\small
\be
\label{16122026-man02-ms-01}    \Phi = \frac{1}{s!} \AAc^{\Ih_1} \ldots \AAc^{\Ih_s} \Phi^{\Ih_1\ldots \Ih_s}\,.
\ee
}
\! For $s=0$, $s=1$, and $s\geq 2$, the component fields $\Phi^{\Ih_1\ldots \Ih_s}$ \rf{16122026-man02-ms-01} are the respective  scalar, vector, and totally symmetric traceless tensor fields  under $E(A)dS_{d-1}$ algebra. Field $\Phi$ \rf{16122026-man02-ms-01} satisfies the following conditions:
\be
\label{16122026-man02-ms-02} ( N_\AAc - s) \Phi = 0\,, \qquad \bar\AAc^\Ih \bar\AAc^\Ih \Phi = 0\,.
\ee
In view of the constraint $\YY^\Ih \AAc^\Ih=0$, only $\YY$-transversal vector and tensor
fields make a contribution to $\Phi$.

\noinbf{Solution for spin operators $\BB^\Ih$, $\MM^{\Ih\Jh}$ in generic approach}. The spin operator $\MM^{\Ih\Ih}$ for arbitrary-spin totally symmetric fields is well known \rf{17122026-man02-30},  while the operator $\BB^\Ih$ vanishes. This leads to a somewhat unexpected solution for the 2nd-order Casimir operator $\CC_2$ of the $(A)dS_{d+1}$ algebra. All in all, we obtain
\beq
\label{16122026-man02-ms-10} && \BB^\Ih = 0 \,, \qquad \CC_2 =  \rho (\MM^{\Ih\Jh} \MM^{\Ih\Jh} + 2d - 4)\,.
\eeq

Concerning solution \rf{16122026-man02-ms-10}, the following remarks are in order.

\noinbf{i)} In deriving solution \rf{16122026-man02-ms-10}, we do not use constraints \rf{16122026-man02-ms-02}, and hence our solution obeys basic equations \rf{04122026-man-80} strongly. Constraints \rf{16122026-man02-ms-02} are required to describe the irreducible spin-$s$ massless field. For example, ignoring the tracelessness  constraint, we get the solution for a spin-$s$ triplet massless field. For the reader's convenience, we note the various Lorentz-covariant studies of the triplet field in Refs.\cite{Bengtsson:1986ys,Pashnev:1989gm,Francia:2002pt,Sagnotti:2003qa, Sorokin:2008tf,Sorokin:2018djm,Francia:2016weg}.

\noinbf{ii)} It is instructive to verify that solution for $\CC_2$ \rf{16122026-man02-ms-10} leads to the correct eigenvalue of $\CC_2$ for irreducible spin-$s$ massless totally symmetric field in $(A)dS_{d+1}$ given by
\be
\label{16122026-man02-ms-20}   \CC_2 = -2\rho(s-1)(s+d-2).
\ee
To this end, using \rf{16122026-man02-ms-02}, we find
{\small
\be\label{16122026-man02-ms-25}
\MM^{\Ih\Jh} \MM^{\Ih\Jh}\Phi = - 2s(s+d-3)\Phi\,,
\ee
}
\!where the full expression for $\MM^{\Ih\Jh}\MM^{\Ih\Jh}$ given explicitly in \rf{04122026-man-74}   demonstrates that to diagonalize $\MM^{\Ih\Jh} \MM^{\Ih\Jh}$ we should use constraints in \rf{16122026-man02-ms-02}. Plugging \rf{16122026-man02-ms-25} into \rf{16122026-man02-ms-10}, we get \rf{16122026-man02-ms-20}.

\noinbf{iii}) Remarkably, solution \rf{16122026-man02-ms-10} is  also valid for a finite or infinite tower of massless fields. Introducing  the following tower of massless fields $\Phibf = \sum_s \Phi_s$, we note that solution \rf{16122026-man02-ms-10} remains valid for the tower $ \Phibf$.

\noinbf{iv)} Throughout this paper, all fields are taken to be singlets of an internal symmetry algebra. Patterns for the incorporation of internal symmetries may be found, e.g., in Refs.\cite{Konstein:1989ij,Metsaev:1991nb,Skvortsov:2020wtf,Skvortsov:2018jea}.

\noinbf{Solution for spin operators $B^I$, $M^{IJ}$ in Lagrangian approach}. The above-given relations  are straightforwardly extended to the Lagrangian approach. In \rf{16122026-man02-ms-01}-\rf{16122026-man02-ms-25}, we just make the replacements  $\AAc^\Ih \rightarrow \alpha^I$, $\bar\AAc^\Ih \rightarrow \alphab^I$, $N_\AAc\rightarrow N_\alpha$, $\BB^\Ih \rightarrow B^I$, $\MM^{\Ih\Jh}\MM^{\Ih\Jh} \rightarrow M^{IJ}M^{IJ}$. In place of $\MM^{\Ih\Jh}$ we use $M^{IJ}$ given in \rf{17122026-man02-30}. The field $\Phi^{\Ih_1\ldots \Ih_s}$ is replaced by the $so(d-1)$ algebra field $\Phi^{I_1\ldots I_s}$, which is free of the $\YY$-transversality constraint.

\section{ \large Totally symmetric massive and partially-massless fields }\label{sec-05}

The study of massive AdS fields is motivated, among other things, by potentially interesting applications to AdS strings. The Lagrangian metric-like and frame-like formulations of massive fields were developed in Refs.\cite{Zinoviev:2001dt,Zinoviev:2008ze,Ponomarev:2010st}. A simple form of the metric-like Lagrangian in terms of the de Donder divergence was given in Ref.\cite{Metsaev:2009hp}. BRST studies of massive fields may be found in Refs.\cite{Buchbinder:2005ua,Buchbinder:2006ge,Metsaev:2026tym}.
An interesting discussion of gauge-invariant off-shell formulations for 3D massive higher-spin supermultiplets is given in Ref.\cite{Buchbinder:2026oou}.

Partially-massless fields introduced in Ref.\cite{Deser:2001xr} also remain the focus of current research. The metric-like and frame-like Lagrangian formulations of a partially-massless field were investigated in Refs.\cite{Zinoviev:2001dt,Skvortsov:2006at}. Application of the light-cone gauge and BRST approaches to partially-massless fields formulated in terms of bosonic spinor-like oscillators may be found in Refs.\cite{Metsaev:2022ndg,Buchbinder:2026cmo}. Chiral partially-massless fields were investigated  in Ref.\cite{Basile:2022mif}, while steps towards higher-spin gravity involving partially-massless fields may be found in Refs.\cite{Joung:2015jza,Brust:2016zns}. A discussion of interacting partially-massless fields may be found, e.g., in Refs.\cite{Joung:2012rv,Joung:2019wwf,Boulanger:2012dx,Zinoviev:2025tpx}.

We now discuss totally symmetric massive, partially-massless fields in $(A)dS_{d+1}$, $d\geq 3$. We review solution for the spin operators within the generic light-cone gauge approach and show how this solution is represented in terms of spin operators entering Lagrangian formulation with shifted and warped parametrization of $(A)dS_{d+1}$.

\subsection{\large Solution for spin operators}

\noinbf{Field content}. To discuss massive and partially-massless fields within the generic light-cone approach we use the spin variables $\SSc = \AAc^\Ih$, $\zeta$, where oscillators $\AAc^\Ih$ are $\YY$-transversal, $\YY^\Ih \AAc^\Ih=0$. Expansion of the field $\Phi=\Phi(x^+,\YY^-,\YY^\Ih, \AAc^\Ih,\zeta)$ in $\AAc^\Ih$ and $\zeta$ then takes the form
{\small
\beq
\label{16122026-man02-mp-01} &&  \Phi = \sum_{n=s-t}^s \frac{\zeta^{s-n}}{n!\sqrt{(s-n)!}} \AAc^{\Ih_1} \ldots \AAc^{\Ih_n}\Phi^{\Ih_1\ldots \Ih_n}\,,
\nonumber\\
&& \hspace{1cm}t = s \hbox{ for massive field}; \qquad t = 1,\ldots,s-1\,, \hbox{for partially-massless fields};\qquad
\eeq
}
where fields $\Phi^{\Ih_1\ldots \Ih_n}$ in \rf{16122026-man02-mp-01}, are scalar, vector, and totally symmetric tensor fields under the $E(A)dS_{d-1}$ algebra. The field $\Phi$ satisfies the following homogeneity and tracelessness conditions:
\be
\label{16122026-man02-mp-05}  \big( N_\AAc + N_\zeta - s) \Phi = 0\,,\qquad \bar\AAc^\Ih \bar\AAc^\Ih \Phi = 0\,,
\ee
where the notation we use may be found in App.~\ref{app-notation}. For totally symmetric fields, the spin operator  $\MM^{\Ih\Jh}$ is well known and is given in \rf{17122026-man02-30}. We now discuss the solution for $\BB^\Ih$.

\noinbf{Spin operator $\BB^\Ih$ in generic approach}. Our solution for the spin operator $\BB^\Ih$ can be presented as %
\beq
\label{16122026-man02-mp-10} && \BB^\Ih = \bbf \AAc^\Ih + \AAc_\Trmsm^\Ih \bar\bbf \,, \qquad \bbf := \zeta b_{N_\zeta}\,, \qquad \bar\bbf : = b_{N_\zeta}\zetab\,,
\nonumber\\[-5pt]
&& \hspace{3.2cm} \qquad  b_{N_\zeta} : = \NN_{N_\zeta} \BB_{N_{\zeta}}\,, \qquad \NN_{N_\zeta} := \Big(\frac{2s + d-3-N_\zeta}{2s +d-3 - 2 N_\zeta}\Big)^{1/2}\,,\qquad
\eeq
}
\!where $\AAc_\Trmsm^\Ih$ is given in \rf{17122026-man02-30}, while the operator $\BB_{N_\zeta}$ is given by
\beq
\label{16122026-man02-mp-15} && \BB_{N_\zeta} = \big[\big(E_0 + \sqrt{-\rho}(s - 2 - N_\zeta)\big)\big(E_0 - \sqrt{-\rho}(s + d - 2 - N_\zeta)\big)\big]^{1/2}
\nonumber\\
&& \hspace{0.8cm}  = \big[ m^2 - \rho N_\zeta (2s+d-4-N_\zeta) \big]^{1/2}\!, \hspace{1.8cm} \hbox{for massive field;}\qquad
\nonumber\\
\label{16122026-man02-mp-20} && \BB_{N_\zeta} =   \frac{1}{R}\big[(t- N_\zeta)(2s + d - 4 - t - N_\zeta)\big]^{1/2}\,, \hspace{0.9cm} \hbox{for partially-massless field.}
\eeq
\!The remaining notation is presented in App.~\ref{app-notation}. For massive field \rf{16122026-man02-mp-15}, $m^2$ stands for the square of the standard mass parameter. For a field in $AdS$, the parameter $E_0$ has an interpretation as the lowest eigenvalue of the energy operator. Various helpful relations between the energy parameter $E_0$, mass parameter $m$, spin $s$, and depth $t$ may be found in \rf{04122026-man-86}-\rf{04122026-man-96} in App.~\ref{app-notation}. Before proceeding, we introduce the definition  of

\noinbf{Classical unitarity}. In terms of the component fields, the scalar product of the field $\Phi$ can schematically be written as
{\small
\be \label{16122026-man02-mp-30}
\Phi^\dagger \Phi = \sum_{n} \frac{\varepsilon_n}{n!} \Phi^{\Ih_1\ldots \Ih_n\dagger}  \Phi^{\Ih_1\ldots \Ih_n}\,, \quad  \varepsilon_n-\hbox{real-valued}.
\ee
}
Recall that the operator $\BB^\Ih$ should be Hermitian. If $\BB^\Ih$ and the measures $\varepsilon_n$ meet the following requirements
\be
\label{16122026-man02-mp-35} \abf) \quad \Phi^\dagger \BB^{\Ih\dagger} \Phi = \Phi^\dagger \BB^\Ih \Phi \,, \qquad \bbf) \quad \varepsilon_n > 0 \ \hbox{for all} \ n\,,
\ee
then a dynamical system is referred to as a classically unitary system in this paper.
The requirement \abf) implies that the action of the associated Lagrangian formulation is real-valued, while the requirement \bbf) tells us that the kinetic terms of all fields $\Phi^{\Ih_1\ldots \Ih_n}$ appear in the action with the correct sign. The following remarks are in order.

\noinbf{i)} For the massive field, $\varepsilon_n=1$ for all $n$, i.e., the requirement \bbf) is fulfilled,  while, using  \rf{16122026-man02-mp-15}, we note that the spin operator $\BB^\Ih$ meets the requirement \abf) provided the square of the mass satisfies the well-known constraints
{\small
\beq
&& m^2 > 0\,, \hspace{4cm} \hbox{for} \  AdS_{d+1};
\nonumber\\
&& m^2 > \frac{1}{R^2}(s-1)(s+d-3), \hspace{0.5cm} \hbox{for} \ dS_{d+1} \qquad (\hbox{Higuchi bound})\,.
\eeq
}
\noinbf{ii)} For the partially-massless field in $AdS_{d+1}$,  it is well known that the requirements \abf) and \bbf) cannot simultaneously be fulfilled. The same happens in our light-cone gauge approach, where either requirement \abf) or \bbf) can be satisfied, but not both. We decide to respect \abf) and ignore \bbf). Our solution \rf{16122026-man02-mp-15} tells us that the requirement \abf) is fulfilled, while from the commutators and the Hermitian conjugation rules for the oscillator $\zeta$ presented in \rf{17122026-man02-15} in  App.~\ref{app-notation}, we obtain $\varepsilon_n=(-)^{s-n}$  and hence the requirement \bbf) is not satisfied.

\noinbf{iii)} For the partially-massless field in $dS_{d+1}$,  our solution \rf{16122026-man02-mp-15} tells us that the requirement \abf) is fulfilled, while from the commutators and the Hermitian conjugation rules for the oscillator $\zeta$ presented in \rf{17122026-man02-15} in  App.~\ref{app-notation}, we obtain $\varepsilon_n=1$  and hence the requirement \bbf) is also satisfied. Hence, the partially-massless field respects classical unitarity, and  our results are in agreement with the previously reported results in the literature.

\noinbf{Solution for spin operators $B^I$, $M^{IJ}$ in Lagrangian approach}. The above-given relations  are straightforwardly extended to the Lagrangian approach. In \rf{16122026-man02-mp-01}-\rf{16122026-man02-mp-10} we just make the replacements  $\AAc^\Ih \rightarrow \alpha^I$, $\bar\AAc^\Ih \rightarrow \alphab^I$, $N_\AAc \rightarrow N_\alpha$, $\AAc_\Trmsm^\Ih \rightarrow \alpha_\Trmsm^I$, $\BB^\Ih \rightarrow B^I$, where $N_\alpha$, $\alpha_\Trmsm^I$, $M^{IJ}$ are given in \rf{17122026-man02-30} and, in place of $\MM^{\Ih\Jh}$, we use $M^{IJ}$ \rf{17122026-man02-30}. Operators $\bbf$, $\bar\bbf$ \rf{16122026-man02-mp-10}, \rf{16122026-man02-mp-15} are not changed. The fields $\Phi^{\Ih_1\ldots \Ih_n}$ \rf{16122026-man02-mp-01} are replaced by the $so(d-1)$ algebra fields $\Phi^{I_1\ldots I_n}$ which are free of the $\YY$-transversality constraint.

\section{ \large Continuous-spin field }\label{sec-06}

In view of various interesting features, a continuous-spin field (CSF) is attracting some interest at the present time. A Lagrangian description of a free CSF was proposed recently in Refs.\cite{Schuster:2013pta,Najafizadeh:2015uxa}. For review, see Refs.\cite{Bekaert:2006py,Bekaert:2017khg}. Interacting CSF by using a worldline approach was studied in Refs.\cite{Schuster:2023xqa,Schuster:2023jgc,Kundu:2025mzm}, while the use of a field-theoretical approach may be found in Refs.\cite{Metsaev:2017cuz,Bekaert:2017xin,Rivelles:2018tpt,Metsaev:2018moa, Metsaev:2025qkr,Metsaev:2025wcv}. Lagrangian metric-like and frame-like formulations of free CSF in AdS were developed in Refs.\cite{Metsaev:2016lhs,Metsaev:2017ytk,Khabarov:2017lth}, while the light-cone gauge formulation of free CSF was studied in Refs.\cite{Metsaev:2019opn,Metsaev:2025nbm}. A mixed-symmetry free CSF in AdS and flat spaces was investigated by various methods in Refs.\cite{Metsaev:2017myp,Alkalaev:2017hvj, Metsaev:2021zdg,Golubtsova:2025eei}, while application of the BRST approach to the study of CSF in flat space may be found in Refs.\cite{Bengtsson:2013vra,Metsaev:2018lth,Buchbinder:2018yoo, Buchbinder:2020nxn,Burdik:2019tzg}.
For $AdS_4$, BRST studies of CSF may be found in Refs.\cite{Buchbinder:2024jpt,Buchbinder:2024vli}, while for $AdS_{d+1}$, $d\geq 3$ see Ref.\cite{Metsaev:2026tym}. A continuous-spin (super)particle in AdS was considered in Ref.\cite{Buchbinder:2025gsr}, while Wigner constraints for CSF in AdS were investigated in Ref.\cite{Astrakhantsev:2026mby}. Discussion of a universal model of CSF and a world-sheet description may be found in Refs.\cite{Lyakhovich:1996we,Lyakhovich:2025inf}. For the study of CSF amplitudes and a more complete list of references to the recent and earlier literature, see Ref.\cite{Basile:2026ntj}. Though in Refs.\cite{Font:2013hia,Alabbasi:2026kbf} it was noticed that a CSF does not appear in the perturbative string theory spectrum, one can believe that a CSF  could be realized in full-fledged string theory.

We now proceed with the discussion of the CSF in $(A)dS_{d+1}$, $d\geq 3$. We review a solution for the spin operators within the generic light-cone gauge approach and  comment on how this solution is represented in terms of the spin operators entering the Lagrangian formulation with shifted and warped parametrizations of $(A)dS_{d+1}$ space.

\subsection{\large Solution for spin operators}

\noinbf{Field content}. To discuss a CSF within the generic light-cone gauge approach, we use the spin variables $\SSc = \AAc^\Ih$, $\upsilon$, where the oscillators $\AAc^\Ih$ are $\YY$-transversal, $\YY^\Ih \AAc^\Ih=0$. Expansion of the field $\Phi=\Phi(x^+,\YY^-,\YY^\Ih, \AAc^\Ih,\upsilon)$ in the oscillators $\AAc^\Ih$, $\upsilon$ takes the form
\be
\label{16122026-man02-c-01}   \Phi = \sum_{n=0}^\infty \frac{\upsilon^n}{n!\sqrt{n!}} \AAc^{\Ih_1} \ldots \AAc^{\Ih_n} \Phi^{\Ih_1\ldots \Ih_n}\,,
\ee
where fields $\Phi^{\Ih_1\ldots \Ih_n}$ in \rf{16122026-man02-c-01}, are scalar, vector, and totally symmetric tensor fields under $E(A)dS_{d-1}$ algebra. The field $\Phi$ satisfies the following homogeneity and tracelessness conditions:
\be
\label{16122026-man02-c-05}   \big( N_\AAc - N_\upsilon) \Phi = 0\,,\qquad
\bar\AAc^\Ih \bar\AAc^\Ih \Phi = 0\,,
\ee
where the notation we use may be found in App.~\ref{app-notation}.

\noinbf{Spin operators $\BB^\Ih$ and $\MM^{\Ih\Jh}$}. As before, for totally symmetric fields, the spin operator $\MM^{\Ih\Jh}$ is given in \rf{17122026-man02-30}, while our solution for the spin operator $\BB^\Ih$ can be presented as
\beq
\label{16122026-man02-c-10} && \BB^\Ih = \bbf \bar\AAc^\Ih + \AAc_\Trmsm^\Ih \bar\bbf \,,\qquad \bbf =  \BB_{N_\upsilon}  \NN_{N_\upsilon} \upsilonb\,, \qquad \bar\bbf = \upsilon \NN_{N_\upsilon} \bar\BB_{N_\upsilon}\,,\qquad \BB_{N_\upsilon} \bar\BB_{N_\upsilon} = F_{N_\upsilon}\,,
\nonumber\\
&& F_{N_\upsilon} =   \Big( - \rho \big( N_\upsilon - \frac{d-2}{2}\big)^2 - p^2\Big)\Big(\big(N_\upsilon + \frac{d-2}{2}\big)^2 - q^2\Big)
\nonumber\\
&& \hspace{0.8cm} =\,\, l_p l_{-p} l_q l_{-q}\,, \qquad l_p: = \sqrt{-\rho}\big(N_\upsilon + \frac{d-2}{2}) + p\,, \qquad l_q: = N_\upsilon + \frac{d-2}{2} + q\,,
\nonumber\\
&& \hspace{1cm} \NN_{N_\upsilon} : = \big[(N_\upsilon+1)(2N_\upsilon+d-1)\big]^{-1/2}\,,\qquad \BB_{N_\upsilon}^\dagger = \bar\BB_{N_\upsilon}\,,
\eeq
where the operator $ \AAc_\Trmsm^\Ih$ is given in \rf{17122026-man02-30}, while $p$ and $q$ are labels which in general are complex-valued and turn out to be convenient for classifying CSFs in Ref.\cite{Metsaev:2019opn}. The operators $\BB_{N_\upsilon}$, $\bar\BB_{N_\upsilon}$, where $\BB_{N_\upsilon}^\dagger = \bar\BB_{N_\upsilon}$, depend only on the operator $N_\upsilon$ and labels $p$ and $q$.

We now analyse classical unitarity for a CSF. Before proceeding, we note that the classical unitarity requirement \abf) \rf{16122026-man02-mp-35}  implies that the eigenvalues of the operator $F_\upsilon = \BB_{N_\upsilon}^\dagger \BB_{N_\upsilon}$ should be real and non-negative. Taking this into account, we consider a CSF in $dS$ and $AdS$ in turn.

\noinbf{i)  CSF in $dS_{d+1}$}. For this case, the classical unitarity requirement \bbf) \rf{16122026-man02-mp-35} is satisfied, while the requirement \abf) cannot be  fulfilled for any values of $p$ and $q$. We then conclude that a CSF in $dS_{d+1}$ does not respect classical unitarity. This conclusion is in agreement with the one obtained within the metric-like gauge-invariant formulation of a CSF in $dS_{d+1}$ in Ref.\cite{Metsaev:2016lhs}.

\noinbf{ii)  CSF in $AdS_{d+1}$}. For this case, the requirement \bbf) \rf{16122026-man02-mp-35} is also satisfied, while the requirement \abf) leads to restrictions on the allowed values of the labels $p$ and $q$. These restrictions coincide with those we obtained within the Poincar\'e patch light-cone gauge approach in Ref.\cite{Metsaev:2019opn} (see eq.(3.13) therein as well as the clarifying remark in Sec.~2 of Ref.\cite{Metsaev:2025nbm}). In other words, the classification of a classically unitary CSF in $AdS_{d+1}$ space within the generic light-cone gauge approach we discuss here coincides with the one obtained within the Poincar\'e patch  light-cone gauge approach in Refs.\cite{Metsaev:2019opn,Metsaev:2025nbm}.
In order to link the notation in this paper with the one in Ref.\cite{Metsaev:2019opn}, we make the identification  $\BB_{N_\upsilon} := f_\upsilon$, $\bar\BB_{N_\upsilon} := \fb_\upsilon$ and note that, for the case of $AdS$, the explicit expressions for the operators $f_\upsilon$ and $\fb_\upsilon$ corresponding to various values of $p$ and $q$ may be found in (3.20)-(3.24) of Ref.\cite{Metsaev:2019opn}.

\noinbf{Solution for spin operators $B^I$, $M^{IJ}$ in Lagrangian approach}. The above-given relations  are straightforwardly extended to the Lagrangian approach. In \rf{16122026-man02-c-01}-\rf{16122026-man02-c-10}, we just make the replacements  $\AAc^\Ih \rightarrow \alpha^I$, $\bar\AAc^\Ih \rightarrow \alphab^I$, $N_\AAc \rightarrow N_\alpha$, $\AAc_\Trmsm^\Ih \rightarrow \alpha_\Trmsm^I$, $\BB^\Ih \rightarrow B^I$, where $N_\alpha$, $\alpha_\Trmsm^I$ are given in \rf{17122026-man02-30} and, in place of $\MM^{\Ih\Jh}$, we use $M^{IJ}$ \rf{17122026-man02-30}. The operators $\bbf$, $\bar\bbf$ in \rf{16122026-man02-c-10} are not changed.  The fields $\Phi^{\Ih_1\ldots \Ih_n}$ \rf{16122026-man02-c-01} are replaced by $so(d-1)$ algebra fields $\Phi^{I_1\ldots I_n}$ which are free of the $\YY$-transversality constraint.

\section{ \large Generic and Poincar\'e patch light-cone gauge approaches in $AdS_{d+1}$}\label{sec-07}

A general light-cone gauge approach in the Poincar\'e patch of $AdS$ space was developed in Refs.\cite{Metsaev:1999ui,Metsaev:2003cu}. We used this approach for deriving  the generic approach in $AdS$ space and then straightforwardly generalized the latter approach to $dS$ space.  The procedure of uplifting the approach in Refs.\cite{Metsaev:1999ui,Metsaev:2003cu} to the generic approach is not illuminating. For a better understanding of the generic approach, we prefer to present an inverse way - the derivation of  the light-cone gauge approach in the Poincar\'e patch of $AdS$ from the generic approach.
Therefore, in this section, first, we review the light-cone gauge approach  obtained in \cite{Metsaev:1999ui,Metsaev:2003cu} and, second, we describe how this approach is obtainable from the generic approach. We start with

\medskip
\noinbf{ Light-cone frame of $AdS_{d+1}$ algebra in conformal algebra basis}. Relativistic symmetries of $AdS_{d+1}$ are described by $so(d,2)$ algebra given in \rf{04122026-man-20} when $\epsilon=-1$. We use the conformal algebra basis in which the generators and the flat metric tensor  are decomposed as
{\small
\beq
\label{14122026-man02-01} && J^{\Ah\Bh} = J^{\oplsm a}\,, \quad J^{\ominsm a}\,, \quad J^{\ominsm\oplsm}\,, \quad J^{ab}\,, \quad a,b = 0,1,\ldots,d-1\,,
\nonumber\\
&& \eta^{\Ah\Bh} = \eta^{\oplsm \ominsm}, \eta^{ab}\,, \qquad \eta^{\oplsm \ominsm}=1\,, \quad \eta^{ab} = (-,+,\ldots,+)\,.
\eeq
}
Commutators for generators \rf{14122026-man02-01} are obtained from \rf{04122026-man-20} by using $\epsilon=-1$ therein. The conformal algebra basis is then defined by relations
\be
\label{14122026-man02-03}  \Prm^a : = \frac{1}{R}J^{\oplsm a}\,, \quad \Krm^a : = R J^{\ominsm a}\,, \quad \Drm : = J^{\ominsm\oplsm}\,, \quad \Jrm^{ab} : = J^{ab}\,.
\ee
Further, in the light-cone frame, the generators and the flat metric tensor are decomposed as
{\small
\beq
\label{14122026-man02-05} && \Prm^+\,,\Prm^-\,,\Prm^i\,,\quad \Krm^+\,,\Krm^-\,,\Krm^i\,,\quad D\,,\quad \Jrm^{+-}\,,\Jrm^{ij}\,,\Jrm^{+i}\,,\Jrm^{-i}\,,\qquad
\nonumber\\
&& \eta^{ab} = \eta^{+-}, \eta^{ij}\,, \qquad \eta^{+-} =1\,, \quad \eta^{ij} = \delta^{ij}\,.
\eeq
}
\noinbf{Light-cone gauge approach in Poincar\'e patch of $AdS_{d+1}$}. Collecting bosonic fields into an index-free field $\phi=\phi(\xrm,z,\SSc)$, we present the light-cone gauge action and the field-theoretical  realization for generators of $so(d,2)$ algebra,%
\footnote{ Light-cone form of $AdS_{d+1}$ space metric: $ds^2=R^2(2d\xrm^+ d\xrm^- +  d\xrm^i d\xrm^i + d\zrm d\zrm)/\zrm^2$, where
$\xrm^+$ is the light-cone time. Conventions for the coordinates and derivatives: $\xrm^I= \{\xrm^i, \zrm$\}, $\partial_{\xrm^i}:= \partial/\partial \xrm^i$,
$\partial_\zrm := \partial/\partial \zrm$, $\partial_{\xrm^\pm}:= \partial/\partial \xrm^\pm$, where we use the indices
$i,j,k,l =1,\ldots, d-2$; $I,J,K,L=1,2,\ldots,d-2, z$. Vectors and scalar products of the $so(d-1)$
algebra are decomposed as $X^I=\{X^i,X^z\}$, $X^I Y^I = X^i Y^i + X^zY^z$. We use the shortcuts, $\xrm^I\xrm^I=\xrm^i\xrm^i+\zrm^2$, $\xrm^I\partial_{\xrm^I} = \xrm^i\partial_{\xrm^i}+\zrm\partial_\zrm\,, \partial_{\xrm^I}\partial_{\xrm^I}=\partial_{\xrm^i}\partial_{\xrm^i} +\partial_\zrm^2$.}
\beq
\label{14122026-man02-10} S  = \int  d\xrm^+ d\xrm^- dV_{d-1} (\partial_{x^-}\phi)^\dagger \big( \Prm^-  - \partial_{\xrm^+} \big) \phi\,, \qquad
G_{\rm f.t} =  \int d\xrm^- dV_{d-1}\, (\partial_{\xrm^-}\phi)^\dagger G \phi\,,
\eeq
$dV_{d-1} :=  d\zrm d^{d-2}\xrm$, where $\Prm^-$ is associated with the Hamiltonian operator,
while $G$ denotes the realization of generators \rf{14122026-man02-05} in terms of differential operators acting on the generating field $\phi$.  Action \rf{14122026-man02-05} is invariant under the transformations $\delta\phi =G\phi$, where $G$ are given by
{\small
\beq
\label{14122026-man02-15} && \Prm^i=\partial_{\xrm^i}\,, \qquad  \Prm^+=\partial_{\xrm^-}\,, \hspace{1cm} \Prm^- =  \frac{1}{ 2\partial_{\xrm^-} } \big( - \partial_{\xrm^I} \partial_{\xrm^I}  + \frac{R^2}{\zrm^2}\, \Arm \big)\,,
\nonumber\\
&& \Jrm^{+-} = \xrm^+ \Prm^- -\xrm^-\partial_{\xrm^-}\,, \hspace{1.3cm} \Jrm^{ij} = \xrm^i\partial_{\xrm^j} - \xrm^j \partial_{\xrm^i} + \Mrm^{ij}\,,
\nonumber\\
&& \Jrm^{+i}=\xrm^+\partial_{\xrm^i}-\xrm^i\partial_{\xrm^-}\,, \hspace{1.9cm} \Jrm^{-i}=\xrm^-\partial_{\xrm^i}-\xrm^i \Prm^- +\Mrm^{-i}\,,
\nonumber\\
&& \Drm = \xrm^+ \Prm^- +\xrm^-\partial_{\xrm^-}+\xrm^I\partial_{\xrm^I} + \frac{d-1}{2}\,,
\nonumber\\
&& \Krm^+ = -\frac{1}{2}(2\xrm^+\xrm^-+\xrm^J\xrm^J)\partial_{\xrm^-} + \xrm^+ \Drm\,,
\nonumber\\
&& \Krm^i = -\frac{1}{2}(2\xrm^+\xrm^-+\xrm^J\xrm^J)\partial_{\xrm^i} +\xrm^i \Drm+\Mrm^{iJ}\xrm^J+\Mrm^{i-}\xrm^+\,,
\nonumber\\
&& \Krm^-=-\frac{1}{2}(2\xrm^+\xrm^- + \xrm^I \xrm^I) \Prm^- + \xrm^- \Drm + \xrm^I \Mrm^{IJ}\frac{ \partial_{\xrm^J}}{\partial_{\xrm^-}}
-\frac{R^2\xrm^i}{2\zrm\partial_{\xrm^-}}[\Mrm^{zi},\Arm] +\frac{1}{\partial_{\xrm^-}}\Brm\,,\qquad
\nonumber\\
&& \hspace{0.8cm} \Mrm^{-i} :=  \Mrm^{iJ}\frac{\partial_{\xrm^J}}{\partial_{\xrm^-}}
-\frac{R^2}{2\zrm\partial_{\xrm^-}}[\Mrm^{zi},\Arm]\,,\qquad \Mrm^{-i}=-\Mrm^{i-}\,,\quad \Mrm^{IJ}=- \Mrm^{JI}\,.
\eeq
}
In \rf{14122026-man02-15}, we use operators $\Arm$, $\Brm$, $\Brm^I$, $\Mrm^{IJ}$,  which are independent of space-time coordinates and derivatives and act on the spin variables $\SSc$ entering the field $\phi(\xrm,\zrm,\SSc)$. We refer to the operator $\Arm$ as the AdS mass operator. We use the decompositions for the operators $\Mrm^{IJ} = \Mrm^{zi}, \Mrm^{ij}$, $\Brm^I = \Brm^z, \Brm^i$ and refer to them as spin operators. $\Mrm^{IJ}$ and $\Brm^I$ constitute a basis of spin operators, while $\Arm$, $\Brm$ can be expressed as
{\small
\be
\label{14122026-man02-20}  \Arm  = \CC_2 + \frac{2}{R} \Brm^z + \frac{1}{R^2}\big( 2\Mrm^{zi}\Mrm^{zi}+\frac{1}{2}\Mrm^{ij}\Mrm^{ij} +\frac{d^2-1}{4}\big)\,,\qquad
\Brm = R \Brm^z + \Mrm^{zi}\Mrm^{zi}\,,\qquad
\ee
}
\!where now $\CC_2$ denotes an eigenvalue of the 2nd-order Casimir operator of $so(d,2)$ algebra. Using relation \rf{14122026-man02-20}, we can cast the expressions for the generators $J^{-i}$, $K^-$ into a more convenient form for comparison with the generic formulation
{\small
\beq
\label{14122026-man02-25} && \Jrm^{-i} = \xrm^-\partial^i - \xrm^i\Prm^- + \frac{R}{2\zrm\partial_{\xrm^-}}\{\Mrm^{iJ}, \Drm^J\} + \frac{R}{\zrm\partial_{x^-}} \Brm^i\,,
\nonumber\\
&& \Krm^- = - \half (2\xrm^+\xrm^-+\xrm^I\xrm^I ) \Prm^- + \xrm^- \Drm
+ \frac{R}{2\zrm\partial_{\xrm^-}} \xrm^I \{\Mrm^{IJ}, \Drm^J\} + \frac{R}{\zrm\partial_{x^-}} \xrm^I \Brm^I\,,
\eeq
}
where $\Drm^I: = \frac{1}{R}(\zrm\partial_{\xrm^I} + \Mrm^{zI})$, $\{a,b\}:=ab + ba$. The basic equations for operators $\Brm^I$, $\Mrm^{IJ}$ may be found in Table VII. These equations and relations \rf{14122026-man02-10}-\rf{14122026-man02-25} constitute the content of the light-cone gauge formulation in the Poincar\'e patch of $AdS_{d+1}$ developed in Refs.\cite{Metsaev:1999ui,Metsaev:2003cu}.

We see that though the basic equations for the spin operators are manifestly $so(d-1)$ covariant, the entire formalism, in view of the use of the Poincar\'e parametrization, demonstrates only $so(d-2)$ covariance. Once we introduce the light-cone coordinates $x^+$, $x^-$, the manifest symmetries of the line element reduce to $so(d-2)$ symmetries. In the flat space limit, $R\rightarrow \infty$, the Poincar\'e patch light-cone gauge approach reduces to the standard light-cone gauge approach in $\Ro^{d,1}$ space. In this limit, the manifest $so(d-1)$ symmetries are restored.

\noinbf{$R^{1,1}$ shifted and warped parametrizations of $AdS_{d+1}$}. The parametrizations are described by two light-cone coordinates $\xrm^+$, $\xrm^-$, where $\xrm^+$ stands for the light-cone time, and by coordinates $\xrm^i$, $\zrm$, $i=1,\ldots,d-2$, in the transverse directions. The parametrizations  are given by
\beq
\label{14122026-man02-30} && \hspace{-1cm} {\bf shifted} \hspace{1cm} ds_{\AdSsm_{d+1}}^2 = \Omega_\zrm^2 ds_{R^{1,1},\shrmsm}^2 + ds_{\EAdSsm_{d-1}}^2\,, \qquad ds_{R^{1,1},\shrmsm}^2 =  \frac{2}{\Omega_\zrm} d\xrm^+\big(d\xrm^- + \frac{\xrm^-}{\zrm}d\zrm\big)\,,
\nonumber\\
&& \hspace{-1cm}  {\bf warped} \hspace{1cm} ds_{\AdSsm_{d+1}}^2 = \Omega_\zrm^2 ds_{R^{1,1}}^2   + ds_{\EAdSsm_{d-1}}^2\,, \qquad ds_{R^{1,1}}^2 =  2d\xrm^+ d\xrm^-\,,
\eeq
where the line element of $EAdS_{d-1}$ space, denoted as $ds_{\EAdSsm_{d-1}}^2$, takes the same form for both parametrizations. This line element and $\Omega_\zrm$ are given by
\beq
\label{14122026-man02-35}  ds_{\EAdSsm_{d-1}}^2 = \frac{R^2}{\zrm^2} (d\xrm^i d\xrm^i + d\zrm d\zrm)\,, \qquad \Omega_\zrm : = \frac{R}{\zrm}\,.
\eeq
Note that the line element $ds_{R^{1,1}}^2$ describes $R^{1,1}$ space, while $ds_{R^{1,1}\,,\shrm}^2$ does not. Making the shift $\xrm^-\rightarrow \Omega_\zrm \xrm^-$ in the line element $ds_{R^{1,1}\,,\shrm}^2$, we obtain $ds_{R^{1,1}}^2$. Hence, we see that, in the warped parametrization,  $AdS_{d+1}$ space is realized as the warped product of $R^{1,1}$ and $EAdS_{d-1}$ spaces. Needless to say, the warped parametrization is the standard Poincar\'e parametrization.

\noinbf{Light-cone gauge action and realization of relativistic symmetries}.  Collecting bosonic fields into an index-free field $\Phi=\Phi(\xrm,z,\SSc)$, we present the light-cone gauge action and the field-theoretical realization for the generators of $so(d,2)$ algebra,
{\small
\beq
\label{14122026-man02-38} && S = \int d\xrm^+ d\xrm^- d\Vrm_{\EAdSsm_{d-1}}\, (\partial_{\xrm^-}\Phi)^\dagger (\Prm^- - \partial_{\xrm^+}\big) \Phi\,,\qquad d\Vrm_{\EAdSsm_{d-1}} = (R/\zrm)^{d-1} d\zrm d^{d-2}\xrm\,,\qquad
\nonumber\\
&& G_{\rm f.t} = \int d\xrm^- d\Vrm_{\EAdSsm_{d-1}}\, (\partial_{\xrm^-}\Phi)^\dagger G \Phi\,,
\eeq
}
where $\Prm^-$ is the Hamiltonian operator,
while $G$ denotes the realization of generators \rf{14122026-man02-05} in terms of differential operators acting on the generating field $\Phi$.  Action \rf{14122026-man02-38}  is invariant under the transformations $\delta\Phi =G\Phi$, where the explicit expressions for the differential operators $G$ and $\Prm^-$ are given in Table VII. The relations for the action, the charges, and the generators in Table VII constitute the content of our light-cone gauge formulation for the fields propagating in $AdS_{d+1}$ space taken to be in the $R^{1,1}$ shifted and warped parametrizations.

The light-cone gauge in Refs.\cite{Metsaev:1999ui,Metsaev:2003cu}, presented above in \rf{14122026-man02-10}-\rf{14122026-man02-25}, is linked with the warped formulation in Table VII by using the following field rescaling:
\be \label{14122026-man02-40}
\Phi = \big(\frac{\zrm}{R}\big)^{ \frac{d-1}{2} } \phi\,,
\ee
where the canonically normalized field $\phi$ enters \rf{14122026-man02-10}-\rf{14122026-man02-25}, while $\Phi$ enters the light-cone gauge formulation for the $R^{1,1}$ warped parametrization of $AdS_{d+1}$. Using \rf{14122026-man02-40} in warped generators in Table VII, we find that those generators take the form given in \rf{14122026-man02-15}-\rf{14122026-man02-25}.

\noinbf{Interrelations between generic and Lagrangian formulations}. The remaining part in this section is devoted to deriving the above-described Lagrangian formulation from the generic one in Sec.~\ref{sec-02}. All the steps are parallel to the ones in Sec.~\ref{sec-03}. We now briefly describe those steps.

\noinbf{Choice of Hamiltonian and light-cone time}. The Hamiltonian is fixed by requiring:
1) $H_\lcrm$ is realized as one of generators \rf{04122026-man-30}; 2) $H_\lcrm$ satisfies the commutators $[J_0^{+-}, H_\lcrm] = - H_\lcrm$, $[D,H_\lcrm]=-H_\lcrm$ and $[J_0^{ij}, H_\lcrm]=0$,  where $J_0^{+-}$ is the generator of $so(1,1)$ algebra \rf{04122026-man-30}, while $J_0^{ij}$ are the generators of $so(d-2)$ algebra spanned by  $J^{ij}$; 3) in the flat space limit, $R\rightarrow \infty$, $H_\lcrm$ reduces to the standard flat space light-cone gauge Hamiltonian. Using these requirements, we find that  the Hamiltonian is uniquely fixed by the generator $J^{\oplsm- }$,
\be
\label{14122026-man-42} H_\lcrm = \frac{1}{R} J^{\oplsm -} \quad \Longleftrightarrow \quad  H_\lcrm = \Prm^-\,,
\ee
where we use notation \rf{14122026-man02-03}, \rf{14122026-man02-05}. After choosing the Hamiltonian, we fix the light-cone time $\xrm^+$ by postulating the equations of motion  $(\partial_{\xrm^+} - \Prm^-)\Phi=0$. This allows us to find the dependence of the generators on the light-cone time $\xrm^+$ by using the standard relations
\beq
\label{14122026-man-45} && G = e^{\xrm^+ \Prm^-} G_0 e^{-\xrm^+\Prm^-}\,,\qquad \Prm^- := \frac{1}{R}\,J_0^{\oplsm-}\,,
\eeq
where $G_0$ are given in \rf{04122026-man-30} and $G$ stands for generators for arbitrary $x^+$. From \rf{14122026-man-45}, we find
{\small
\beq
\label{14122026-man-50} && \Prm^+ = \Prm_0^+,\quad \Prm^i = \Prm_0^i,\quad \Prm^- = \Prm_0^-,  \quad \Jrm^{ij} = \Jrm_0^{ij}, \quad \Jrm^{-i} = \Jrm_0^{-i},  \quad \Krm^- = \Krm_0^-,
\nonumber\\
&& \Jrm^{+i} = \Jrm_0^{+i} + \xrm^+ \Prm^i\,,  \hspace{1.3cm} \Jrm^{+-} = \Jrm_0^{+-} + \xrm^+ \Prm^-\,,
\nonumber\\
&& \Drm = \Drm_0 +  \xrm^+ \Prm^-\,, \hspace{1.5cm} \Krm^i = \Krm_0^i - \xrm^+ \Jrm^{-i}\,,
\nonumber\\
&& \Krm^+ = \Krm_0^+ + x^+ (\Drm_0 + \Jrm_0^{+-}) + \xrm^+ \xrm^+ \Prm^-\,.
\eeq
}
Also, after choosing  the Hamiltonian, we fix action \rf{14122026-man02-38} uniquely by requiring: 1) the equations of motion obtained from the action take the form $(\partial_{\xrm^+} - \Prm^-)\Phi=0$; 2) the action is  invariant under $AdS_{d+1}$ algebra symmetries given by $\delta_G \Phi = G\Phi$.

\noinbf{Finding explicit expressions for generators and identification of parametrization of $AdS_{d+1}$}.  We recall that we identify the parametrization by using the Killing vectors as follows.

First, we borrow generators $G_0$ \rf{06122026-man-38} from the generic formulation \rf{14122026-man-50} and express them in terms of intrinsic coordinates and flat-index covariant derivatives. Namely, recalling that $\YY^\Ih = \{\YY^\oplsm,\YY^i,\YY^\ominsm\}$, we solve the constraint $\YY^\Ih \YY^\Ih = - R^2$ by defining  the intrinsic coordinates $\xrm^i$, $\zrm$,
\beq
\label{14122026-man-55}  \YY^\oplsm = \frac{R^2}{\zrm}\,,\qquad \YY^i = \frac{R \xrm^i}{\zrm}\,,\qquad \YY^\ominsm = -\frac{\xrm^i\xrm^i+\zrm^2}{2\zrm}\,, \qquad \hbox{for shifted and warped};
\eeq
while the intrinsic coordinate $\xrm^-$ is defined as
\be
\YY^- = \xrm^-\,,\quad  \hbox{for shifted}; \qquad\qquad  \YY^- = \Omega_\zrm \xrm^-\,, \quad  \hbox{for warped}; \qquad \Omega_\zrm:=\frac{R}{\zrm}.
\ee

Second, we find the solution for the derivatives $\DD^\Ih= \{\DD^\oplsm,\DD^i,\DD^\ominsm\}$ in terms of the intrinsic coordinates,
{\small
\beq
\label{14122026-man-58} && \DD_{\shrmsm,\wrrmsm}^i = \Drm^i - \frac{\xrm^i}{\zrm} \Drm_{\shrmsm,\wrrmsm}^z\,,\quad \DD_{\shrmsm,\wrrmsm}^\oplsm = - \frac{R}{\zrm} \Drm_{\shrmsm,\wrrmsm}^z\,,\quad  \DD_{\shrmsm,\wrrmsm}^\ominsm = -\frac{\xrm^i}{R} \Drm^i + \frac{\xrm^i\xrm^i-\zrm^2}{2R\zrm} \Drm_{\shrmsm,\wrrmsm}^z\,,\qquad
\nonumber\\
&& \hspace{1.3cm} \Drm_\shrmsm^z := \Drm^z\,, \quad \hbox{for shifted}; \qquad   \Drm_\wrrmsm^z := \Drm^z + \frac{1}{R} N_{\xrm^-}\,,\quad \hbox{for warped}\,,
\nonumber\\
&& \hspace{1.3cm} \Drm^i := \frac{1}{R}(\zrm\partial_{\xrm^i} + \Mrm^{zi}\big)\,,  \qquad \Drm^z := \frac{1}{R} \zrm\partial_\zrm\,, \qquad N_{x^-}: = \xrm^-\partial_{\xrm^-}\,,
\eeq
}
where $\Drm^I=\{\Drm^i,\Drm^z\}$ are flat-index covariant derivatives with $so(d-1)$ connection on $EAdS_{d-1}$. The appearance of $N_{x^-}$ in $\DD_\wrrmsm^I$ is due to the same reasons as in Sec.~\ref{sec-03} (see the text below \rf{06122026-man-56}).

Third, for both parametrizations, we express the embedding space spin operators $\MM^{\Ih\Jh}$,  $\BB^\Ih$ in terms of the flat-frame spin operators $\Mrm^{IJ}$, $\Brm^I$ as follows
{\small
\beq
\label{14122026-man-65}&& \MM^{ij} = \Mrm^{ij} - \frac{\xrm^i}{\zrm} \Mrm^{zj} + \frac{\xrm^j}{\zrm} \Mrm^{zi}\,,\hspace{1cm} \MM^{\ominsm\oplsm} = - \frac{\xrm^i}{\zrm} \Mrm^{zi}\,.
\nonumber\\
&&  \MM^{\oplsm i} = - \frac{R}{z} \Mrm^{zi}\,, \hspace{1cm} \MM^{\ominsm i} = M^{ij} \frac{\xrm^j}{R} - \frac{\xrm^i \xrm^j}{R\zrm} \Mrm^{zj} +
\frac{\xrm^j\xrm^j-\zrm^2}{2R\zrm} \Mrm^{zi}\,,
\nonumber\\
&& \BB^i = \Brm^i - \frac{\xrm^i}{\zrm} \Brm^z\,, \qquad \BB^\oplsm = -\frac{R}{\zrm} \Brm^z\,, \qquad  \BB^\ominsm = - \frac{\xrm^i}{R} \Brm^i + \frac{\xrm^i\xrm^i-\zrm^2}{2R\zrm} \Brm^z\,.\qquad
\eeq
}
\!Using expressions \rf{14122026-man-55}-\rf{14122026-man-65}, we find the generators of $AdS_{d+1}$ algebra given in Table VII.

Finally, using the light-cone gauge generators $G$ in Table II, we find the Killing vectors $\xi^G$ by using the relation
\be
\label{14122026-man-75} \xi^G  = G\big|_{ \Prm^- \rightarrow  \partial_{\xrm^+},\,\, \Mrm^{IJ}=0, \Brm^I =0}\,.
\ee
The Killing vectors obtained in this way coincide with Killing vectors for the $R^{1,1}$ shifted and warped parametrizations of $AdS_{d+1}$.

\newpage

{\small
\noinbf{Table VII}. Light-cone gauge generators $G$ of $AdS_{d+1}$ algebra expressed in terms of intrinsic coordinates $\xrm^+$, $\xrm^-$, $\xrm^i$, $\zrm$, spin operators $\Mrm^{IJ}$, $\Brm^I$, and flat-index covariant derivative $\Drm^I$ with $so(d-1)$ algebra connection on $EAdS_{d-1}$. We note the decompositions $\Mrm^{IJ}= \{\Mrm^{ij},\Mrm^{zi}\}$, $\Brm^I= \{\Brm^i,\Brm^z\}$, $\Drm^I = \{\Drm^i,\Drm^z\}$\,, $\xrm^I = \{\xrm^i,\zrm\}$\,, $\partial_{\xrm^I} = \{\partial_{\xrm^i},\partial_\zrm\}$\,, and the scalar product $\Xrm^I \Yrm^I = \Xrm^i \Yrm^i + \Xrm^z \Yrm^z$.
\vspace{-6pt}
\begin{center}
\begin{tabular}{|l|l|l|}
\hline &&
\\[-2mm]
$G$  $\hspace{-0.3cm}$ & \hbox{\hspace{0.5cm} $R^{1,1}$ shifted parametrization of $(A)dS_{d+1}$}  &  \hbox{ \hspace{0.5cm}  $R^{1,1}$ warped parametrization of $(A)dS_{d+1}$}
\\[2mm]
\hline &&
\\[-2mm]
$P^+$ & $  \frac{R}{\zrm} \partial_{\xrm^-}  $ & $  \partial_{\xrm^-} $
\\[3mm]
\hline &&
\\[-3mm]
$P^i$  & $  \partial_{\xrm^i} $  & $ \partial_{\xrm^i} $
\\[1mm]
\hline &&
\\[-2mm]
$J^{+-} $  & $ - N_{x^-} + x^+ P^- $ &  $ - N_{x^-} + x^+ P^- $
\\[1mm]
\hline &&
\\[-2mm]
$J^{+i}$  & $-  \frac{R}{\zrm} \xrm^i \partial_{\xrm^-} + \xrm^+ \Prm^i $ & $ - \xrm^i \partial_{\xrm^-} + \xrm^+ \Prm^i$
\\[2mm]
\hline &&
\\[-2mm]
$J^{ij} $  & $ x^i \partial_{x^j} - x^j \partial_{x^i} + M^{ij}$ & $   x^i \partial_{x^j} - x^j \partial_{x^i} + M^{ij} $
\\[2mm]
\hline &&
\\[-2mm]
$D$  & $ N_\xrm + \xrm^+ \Prm^- $ & $ N_\xrm + N_{x^-} + \xrm^+ \Prm^- $
\\[2mm]
\hline &&
\\[-2mm]
$ K^+ $  &
$ - \frac{R}{2z} \xrm^2  \partial_{\xrm^-} + \xrm^+(N_\xrm - N_{\xrm^-})+ \xrm^ + \xrm^+ \Prm^- \hspace{-0.2cm} $  & $ - \half \xrm^2 \partial_{\xrm^-} + \xrm^+ N_\xrm + \xrm^ + \xrm^+ \Prm^- \hspace{-0.2cm}
$
\\[2mm]
\hline &&
\\[-2mm]
$ K^i $  &
$\begin{array}{l}
- \half \xrm^2 \partial_{\xrm^i} + \xrm^i N_\xrm + \Mrm^{iJ} \xrm^J - \xrm^+ \Jrm^{-i}
\end{array}$
& $\begin{array}{l}
- \half \xrm^2  \partial_{\xrm^i} + \xrm^i (N_{\xrm} + N_{\xrm^-}) + \Mrm^{iJ} \xrm^J - \xrm^+ \Jrm^{-i}
\end{array} \hspace{-0.5cm}$
\\[2mm]
\hline &&
\\[-3mm]
$P^-$ & $\frac{R}{2\zrm\partial_{\xrm^-}} \Bigl( \CC_2 - \Box_\extrm  + \frac{1}{2R^2} \Mrm^2\Bigr)  $  & $ \frac{R^2}{2\zrm^2\partial_{\xrm^-}} \Bigl( \CC_2 - \Box_\extrm  + \frac{1}{2R^2} \Mrm^2\Bigr)  $
\\[5mm]
& $+ \frac{1}{R\partial_{\xrm^-}}(\Mrm^{zi}\Drm^i + \Brm^z) $  & $+ \frac{1}{z\partial_{\xrm^-}}(\Mrm^{zi}\Drm^i + \Brm^z) $
\\[2mm]
\hline &&
\\[-3mm]
$J^{-i}$ & $ \xrm^- \Drm^i - \xrm^i \Prm^- + \frac{1}{\partial_{\xrm^-}}\big(\Mrm^{iJ}\Drm^J +  \Brm^i\big)  $  & $ \xrm^- \partial_{\xrm^i} - \xrm^i \Prm^-   $
\\[5mm]
& $  $  & $ + \frac{R}{\zrm\partial_{\xrm^-}}\big(\Mrm^{iJ}\Drm^J +  \Brm^i + \frac{1}{R}\Mrm^{zi}\big) $
\\[2mm]
\hline &&
\\[-3mm]
$K^-$ & $- \half  \xrm^2\Prm^- + \xrm^- \xrm^I \Drm^I  $  & $ - \half  \xrm^2\Prm^- + \xrm^- \big(N_\xrm + N_{\xrm^-}\big)   $
\\[5mm]
& $ +  \frac{1}{\partial_{\xrm^-}} \xrm^I \big(  \Mrm^{IJ} \Drm^J + \Brm^I\big) $  & $ +  \frac{R}{\zrm\partial_{\xrm^-}} \xrm^I \big(  \Mrm^{IJ} \Drm^J + \Brm^I + \frac{1}{R}M^{z I}\big)$
\\[2mm]
\hline
\multicolumn{3}{|c|}{}
\\[-3mm]
\multicolumn{3}{|l|}{ $ \hspace{1cm} \begin{array}{l} \Box_\extrm = \Box_\Ermsm - \frac{2}{R}(N_{\xrm^-}+1) \Drm^z + \frac{1}{R^2} N_{\xrm^-}(N_{\xrm^-}+d) \hspace{1cm}  \hbox{for shifted}
\\[7pt]
\Box_\extrm = \Box_\Ermsm - \frac{2}{R}  \Drm^z \hspace{6cm}  \hbox{for warped}
\end{array}  $      }
\\[-4mm]
\multicolumn{3}{|c|}{}
\\[2mm]
\cline{1-3}
\multicolumn{3}{|c|}{}
\\
\multicolumn{3}{|l|}{ $ \hspace{1cm}
\begin{array}{l}
N_{\xrm^-}:=\xrm^-\partial_{\xrm^-}\,,\quad N_\xrm^: = \xrm^i\partial_{\xrm^i}+ \zrm\partial_\zrm\,,\qquad \xrm^2:= \xrm^i \xrm^i+\zrm^2\,,   \quad \Mrm^2 := \Mrm^{ij}\Mrm^{ij} + 2\Mrm^{zi}\Mrm^{zi}
\\[7pt]
\Box_\Ermsm = \Drm^i \Drm^i + \Drm^z \Drm^z + \frac{(2-d)}{R} \Drm^z\,, \quad  \Drm^i = \frac{1}{R}(\zrm \partial_{\xrm^i} + \Mrm^{zi})\,, \quad \Drm^z = \frac{1}{R}\zrm \partial_{\zrm}
\\[7pt]
\hbox{\bf Basic equations for spin operators}:
\\[5pt]
{} [\Brm^I,\Brm^J] = \Bigl(\CC_2 + \frac{1}{2R^2}\big(\Mrm^2 +
d^2-3d+4 \big) \Bigr) \Mrm^{IJ} -\frac{1}{R^2} (\Mrm^3)^{[I|J]}\,,
\\[8pt]
{} [\Mrm^{IJ},\Brm^K] = \eta^{JK} \Brm^I - \eta^{IK} \Brm^J\,, \qquad [\Mrm^{IJ},\Mrm^{KL}] = \eta^{JK} \Mrm^{IL} + 3 \ \hbox{terms}\,,
\\[8pt]
{} \Mrm^2:= \Mrm^{IJ}\Mrm^{IJ}\,, \quad (M^3)^{[I|J]} := \half \Mrm^{IK} \Mrm^{KL} \Mrm^{LJ} - (I\leftrightarrow J)\,.
\\[-5pt]
\phantom{m}
\end{array} $}
\\
\hline
\end{tabular}
\end{center}
}

\section{ Conclusions } \label{sec-08}

The light-cone gauge formulation proposed in Refs.\cite{Metsaev:1999ui,Metsaev:2003cu} exploits the Poincar\'e parametrization of $AdS_{d+1}$ space. This formulation is manifestly covariant only with respect to $so(d-2)$ algebra symmetries, in contrast to the manifest $so(d-1)$ symmetries of the light-cone gauge approach in flat $R^{d,1}$ space. In this paper, we developed a new light-cone formulation which we refer to as the generic light-cone gauge formulation. This formulation is realized on the surface of initial data and has two attractive features.  First, this approach can be used to generate various Lagrangian formulations by choosing a suitable Hamiltonian and the corresponding light-cone time.
As an illustration, by using the generic formulation, we developed new light-cone gauge Lagrangian formulations which we refer to as shifted and warped formulations. These new Lagrangian formulations exhibit manifest symmetries of the $so(d-1)$ algebra in agreement with the manifest $so(d-1)$ symmetries of the standard light-cone approach in flat space $R^{d,1}$. Second, manifest symmetries of the generic formulation are even larger than those of $so(d-1)$ algebra. Namely, for the cases of  $AdS_{d+1}$ and $dS_{d+1}$ spaces, one has the respective manifest $so(d-1,1)$ and $so(d)$ symmetries.

The generic and Lagrangian formulations we develop in this paper are based, among other things, on the use of the spin operators. We presented closed and relatively simple equations for these operators.  Importantly, these equations are applicable on an equal footing to both totally symmetric fields and fields having an arbitrary type of symmetry.
As an illustration, we demonstrated our method for the study of totally symmetric fields by considering  integer-spin massless, massive, and partially-massless fields, as well as a continuous-spin field.
We believe that our approach might have the following interesting generalizations and applications.

The light-cone gauge approach is an effective method for studying interacting strings and fields. The power of this method was demonstrated upon building the string theory interaction vertices in Refs.\cite{Kaku:1974zz,Green:1984fu} and higher-spin massless fields in Ref.\cite{Bengtsson:1983pd}. We expect that application of the generic light-cone gauge formulation might lead to new interesting developments in the problem of arbitrary spin interacting massless and massive (A)dS fields.

The light-cone gauge approach turns out to be helpful for studying supersymmetric theories. Using this approach, cubic interactions for $\NN=1$ and $\NN=4N$ higher-spin supermultiplets in flat space $R^{3,1}$ were built in Refs.\cite{Metsaev:2019dqt,Metsaev:2019aig}. We note also the recent progress in studying Lagrangian formulations for interacting $\NN=2$ higher-spin supermultiplets in $R^{3,1}$ space by using harmonic superspace in Refs.\cite{Buchbinder:2024pjm,Zaigraev:2026jvu,Zaigraev:2026xzr}. See also extensions to $R^{4,1}$ space in Ref.\cite{Buchbinder:2025yef}. Application of our approach to the investigation of Lagrangian formulation for supersymmetric higher-spin fields could be of some interest.

\appendix

\setcounter{section}{0}
\section{ \large Notation and conventions  }\label{app-notation}

Throughout the paper we use the following notation for flat metrics and indices:
{\small
\beq
\label{17122026-man02-01}
\begin{array}{lll}
\eta^{\Ah\Bh} = (\epsilon,-,+,\ldots,+)\,, & \Ah,\Bh,\Ch,\Eh = \bullet, 0,1,\ldots, d\,, & \hbox{$(A)dS_{d+1}$ algebra vector indices}
\\[5pt]
\eta^{AB} = (-,+,\ldots,+)\,,&A,B,C,E = 0,1,\ldots, d\,, & \hbox{$so(d,1)$ algebra vector indices}
\\[5pt]
\eta^{ab} = (-,+,\ldots,+)\,, &a,b,c,e = 0,1,\ldots, d-1\,, \qquad &\hbox{$so(d-1,1)$ algebra vector indices}
\\[5pt]
\eta^{\Ih\Jh} = (\epsilon,+,\ldots,+)\,,&\Ih,\Jh,\Kh,\Lh = \bullet, 1,\ldots, d-1\,, & \hbox{$E(A)dS_{d-1}$ algebra vector indices}\qquad
\\[5pt]
\eta^{IJ} = (+,\ldots,+)\,, &I,J,K,L = 1,\ldots, d-1\,, & \hbox{$so(d-1)$ algebra vector indices}
\\[5pt]
\eta^{ij} = (+,\ldots,+)\,, &i,j,k,l = 1,\ldots, d-2\,, \qquad & \hbox{$so(d-2)$ algebra vector indices}
\end{array}
\nonumber\\
\epsilon = -1 \ \hbox{for} \ AdS_{d+1}\,, EAdS_{d-1} \,, AdS_2;\quad \epsilon = 1 \ \hbox{for} \  dS_{d+1}\,, \ EdS_{d-1}\,, \ dS_2\,.\hspace{3cm}
\eeq
}
The scalar product of two $E(A)dS_{d-1}$ algebra vectors $X^\Ih$,  $Y^\Ih$ is defined as
\beq
\label{17122026-man02-03} X^\Ih Y^\Ih : = \epsilon X^\bullet Y^\bullet + X^I Y^I \,.
\eeq
In light-cone frame the flat $\eta$-tensors are decomposed as
\beq
\label{17122026-man02-05} \eta^{\Ah\Bh} = \{\eta^{+-},\eta^{\Ih\Jh}\}, \quad \eta^{AB} = \{\eta^{+-},\eta^{IJ}\}\,, \quad \eta^{ab} = \{\eta^{+-},\eta^{ij}\}\,, \qquad \eta^{+-} = 1\,,
\eeq
and hence the scalar products of the respective $(A)dS_{d+1}$, $so(d,1)$, and $so(d-1,1)$ algebras vectors take the form
\beq
\label{17122026-man02-07} && X^\Ah Y^\Ah =  X^+ Y^- + X^- Y^+ + X^\Ih Y^\Ih\,,
\nonumber\\
&& X^A Y^A =  X^+ Y^- + X^- Y^+ +  X^I Y^I \,, \qquad X^a Y^a =  X^+ Y^- + X^- Y^+ +  X^i Y^i\,. \qquad
\eeq

The creation operators $\AAc^\Ih$, $\alpha^I$, $\zeta$, $\upsilon$ and the respective annihilation operators $\bar\AAc^\Ih$, $\alphab^I$, $\zetab$, $\upsilonb$ are referred to as oscillators. The oscillators $\AAc^\Ih$, $\bar\AAc^\Ih$ are $\YY$-transversal: $\YY^\Ih \AAc^\Ih= 0$, $\YY^\Ih \bar\AAc^\Ih= 0$. The commutators, hermiticity rules and the vacuum are defined by the relations
{\small
\beq
\label{17122026-man02-15}  && [\bar\AAc^\Ih,\AAc^\Jh]\! =\! \theta^{\Ih\Jh},\quad [\alphab^I,\alpha^J] = \eta^{IJ},  \quad   [\zetab,\zeta]=\eta_\zeta\,, \quad   [\upsilonb,\upsilon]=1\,, \hspace{0.5cm}
\nonumber\\
&& \{\AAc^\Ih\,,\alpha^I\,,\zeta\,,\upsilon\}^\dagger  = \{ \bar\AAc^\Ih\,, \alphab^I\,, \zetab\,,  \upsilonb\}\,, \qquad  \{\bar\AAc^\Ih\,, \alphab^I\,, \zetab\,, \upsilonb\} |0\rangle = 0\,,\qquad
\eeq
}
where $\eta^{IJ}$ is given in \rf{17122026-man02-01}, while $\theta^{\Ih\Jh}:=\eta^{\Ih\Jh} - \rho \YY^\Ih\YY^\Jh$. Also we use $\eta_\zeta=1$ for massive field in $(A)dS_{d+1}$, $\eta_\zeta=-1$ for partial-massless field in $AdS_{d+1}$, and $\eta_\zeta = 1$ for partial-massless field in $dS_{d+1}$.
The following notation for various quantities constructed out of the oscillators is used:
\beq
\label{17122026-man02-30} &&  N_\AAc : = \AAc^\Ih \bar\AAc^\Ih\,, \hspace{0.5cm}  \hspace{0.5cm} N_\alpha : = \alpha^I \alphab^I  \,, \hspace{0.5cm} N_\zeta: = \eta_\zeta\zeta\zetab\,, \hspace{0.5cm} N_\upsilon: = \upsilon\upsilonb\,, \hspace{1.1cm}
\nonumber\\
&& \AAc_\Trmsm^\Ih = \AAc^\Ih - \AAc^\Jh\AAc^\Jh (2N_\AAc + d-1)^{-1}\,\bar\AAc^\Ih\,,\qquad \MM^{\Ih\Jh} = \AAc^\Ih \bar\AAc^\Jh - \AAc^\Jh \bar\AAc^\Ih\,,
\nonumber\\
&& \alpha_\Trmsm^I = \alpha^I - \alpha^J\alpha^J (2N_\alpha + d-1)^{-1}\,\alphab^I\,, \hspace{1.2cm} M^{IJ} = \alpha^I \alphab^J - \alpha^J \alphab^I\,.
\eeq

\noinbf{Totally symmetric fields}. For totally symmetric fields relations given in \rf{04122026-man-46}, \rf{04122026-man-65} are simplified. Namely the expression for $\MM^{\Ih\Jh}$ takes the form above-given in \rf{17122026-man02-30}. For such $\MM^{\Ih\Jh}$  we note the following helpful relations:
{\small
\beq
\label{04122026-man-74}  && \MM^{\Ih\Jh} \MM^{\Ih\Jh} = 2\AAc^\Ih\AAc^\Ih \bar\AAc^\Jh \bar\AAc^\Jh - 2 N_\AAc(N_\AAc + d-3)  \,,
\\
\label{04122026-man-75} && (\MM^3)^{[\Ih|\Jh]} = \Big(-\half \MM^2 + \frac{(d-3)(d-4)}{2}\Big)\MM^{\Ih\Jh}\,.
\eeq
}
\!Using \rf{04122026-man-75}, we get more simple basic equations for spin operator $\BB^\Ih$ \rf{04122026-man-46} and the 4th order Casimir operator of $(A)dS_{d+1}$ algebra \rf{04122026-man-65},
{\small
\beq
\label{04122026-man-80} && [\BB^\Ih,\BB^\Jh] = \big( \CC_2 - \rho(\MM^2 + 2d - 4)\big) \MM^{\Ih \Jh}\,,
\\
\label{04122026-man-81} && \CC_4 = \BB^\Ah \BB^\Ah - \half \big(\CC_2 - \frac{\rho}{2}(\MM^2 +2d -4)\big)\MM^2\,.
\eeq
}

\noinbf{Bra and ket vectors conventions}. To simplify our formulas, we omit the bra-ket notation. Namely, a quadratic form $\Phi^\dagger X \Phi$ entering a Lagrangian, where an operator $X$ is made of oscillators, is defined by the relations
\beq
\Phi^\dagger X \Phi : = \langle \Phi|X|\Phi\rangle\,, \quad |\Phi\rangle: = \Phi|0\rangle\,, \quad \langle \Phi|:= (|\Phi\rangle)^\dagger\,.
\eeq
Also, we use the shorthand $X\Phi$ in place of the expression $X|\Phi\rangle$.

\noinbf{Casimir operators and labels $E_0$, $s$, $p$, $q$}. We represent the eigenvalues of the 2nd- and 4th-order Casimir operators of the $(A)dS_{d+1}$ algebra on an equal footing as
{\small
\beq
\label{04122026-man-86} \CC_2 = E_0(E_0-d\sqrt{-\rho}) + s(s+d-2)\,, \quad \CC_4 = (E_0-\sqrt{-\rho})(E_0-(d-1)\sqrt{-\rho})s(s+d-2)\,,\qquad
\eeq
}
\!where, $s$ is the spin parameter for field in $(A)dS_{d+1}$. For the case of $AdS_{d+1}$, the $E_0$ is the lowest eigenvalue of the energy operator. We use the following relations for irrep associated with massless, massive, and partially-massless fields:
{\small
\beq
&& \hspace{-1cm} E_0 = \sqrt{-\rho}(s + d-2)\,,\hspace{3.5cm} \hbox{for massless}, s\geq 1\,;
\nonumber\\
&& \hspace{-1cm} E_0= \frac{d}{2}\sqrt{-\rho}  + \sqrt{m^2  -\rho\big(s + \frac{d-4}{2}\big)^2} \,, \qquad \hbox{for massive, $s\geq 1$, and partially-massless, $s\geq 2$};
\nonumber\\
&& \hspace{-1cm} E_0 = \sqrt{-\rho}(s + d - 2 -t )\,,\qquad m^2 = \rho t (2s+ d-4-t)\,, \hspace{0.3cm} \hbox{for partially-massless}, s\geq 2\,.\qquad
\eeq
}
\!For the case of CSF, we use the labels $p$ and $q$ and the corresponding values of $\CC_2$ and $\CC_4$,
{\small
\beq
\label{04122026-man-96} && p: = E_0 - \frac{d}{2}\sqrt{-\rho}\,, \qquad q := s + \frac{d-2}{2}\,,
\nonumber\\
&& \CC_2 = p^2 - \rho  q^2 + \frac{d^2+(d-2)^2}{4}\rho\,, \qquad \CC_4 = \big(p^2 + \frac{(d-2)^2}{4}\rho\big)\big(q^2 - \frac{(d-2)^2}{4}\big)\,.\qquad
\eeq
}

\section{\large  Derivatives and spin operators in $E(A)dS_{d-1}$}\label{alg-d-oper}

\noinbf{Embedding-space description of derivatives and spin operators in $E(A)dS_{d-1}$}. The starting relations for coordinates $\YY^\Ih$, derivatives $\DD^\Ih$ and spin operators $\MM^{\Ih\Jh}$, $\BB^\Ih$ are given by
\beq
\label{25122026-man02-01} \YY^\Ih \YY^\Ih = \rho^{-1}\,, \qquad \YY^\Ih \DD^\Ih = 0 \,,\qquad \YY^\Jh \MM^{\Ih\Jh} = 0 \,,\qquad \YY^\Ih \BB^\Ih = 0 \,.
\eeq
The basic commutators are fixed then to be
\beq
\label{25122026-man02-05} && [\YY^\Kh,J^{\Ih\Jh}] = \eta^{\Kh\Ih} \YY^\Jh  - \eta^{\Kh\Jh} \YY^\Ih \,,\qquad [\DD^\Kh,J^{\Ih\Jh}] = \eta^{\Kh\Ih} \DD^\Jh  - \eta^{\Kh\Jh} \DD^\Ih \,,
\nonumber\\
&& [\BB^\Kh,J^{\Ih\Jh}] = \eta^{\Kh\Ih} \BB^\Jh  - \eta^{\Kh\Jh} \BB^\Ih \,,\qquad [\MM^{\Ih\Jh},J^{\Kh\Lh}] = \eta^{\Jh\Kh} \MM^{\Ih\Lh} + \hbox{3 terms}\,,
\eeq
where $J^{\Ih\Jh}$ are generators of the $E(A)dS_{d-1}$ algebra. All the remaining commutators are obtained by using \rf{25122026-man02-05} . For example, we get
\beq
&& [\DD^\Ih,\YY^\Jh] = \theta^{\Ih\Jh}\,, \qquad [\DD^\Ih,\DD^\Jh] = \rho J^{\Ih\Jh}\,, \qquad \hspace{0.5cm} \theta^{\Ih\Jh} : = \eta^{\Ih\Jh} - \rho \YY^\Ih \YY^\Jh\,,
\nonumber\\
&& [\DD^\Kh,\MM^{\Ih\Jh}] = - \rho \YY^\Ih \MM^{\Kh\Jh} -\rho \YY^\Jh \MM^{\Ih\Kh}\,, \qquad [\DD^\Kh,\BB^\Ih] = - \rho \YY^\Ih \BB^\Kh\,,
\nonumber\\
&& [\DD^2,\YY^\Ih]= 2\DD^\Ih - \rho (d-1) \YY^\Ih\,, \qquad \DD^2:= \DD^\Ih \DD^\Ih\,,
\nonumber\\
&& [\DD^2,\DD^\Ih]= - 2\rho \YY^\Ih \DD^2 + \rho (d-3) \DD^\Ih - 2 \rho (\MM\DD)^\Ih\,.
\eeq
We note also the relations for $J^{\Ih\Jh}$ and $\DD^\Ih$,
\beq
J^{\Ih\Jh} = \YY^\Ih \DD^\Jh - \YY^\Jh \DD^\Ih + \MM^{\Ih\Jh}\,,\qquad \DD^\Ih = \rho \YY^\Jh J^{\Jh\Ih}\,.
\eeq

\noinbf{Intrinsic coordinates description of derivatives in $E(A)dS_{d-1}$}. We use the line element given in \rf{06122026-man-23}. The metric $g_{IJ}$,  its inverse $g^{IJ}$, and $g:=\det g_{IJ}$ are given by
\be
g_{IJ} = \eta^{IJ} + \frac{\rho}{\Omega^2}  x^I x^J\,,\quad g^{IJ} = \eta^{IJ} -  \rho x^I x^J\,,\quad g = \Omega^2\,, \quad \Omega:=(1-\rho x^Ix^I)^{1/2}\,.
\ee
The vielbein basis $e^I$ and the $so(d-1)$ algebra connection $\omega^{IJ}$ we use are given by 
{\small 
\beq
&& e^I = dx^I + \frac{\rho x^I xdx}{\Omega(1+\Omega)}\,,\qquad \omega^{IJ} = \frac{\rho}{1+\Omega} (x^I dx^J - x^J dx^I)\,, \qquad de^I + \omega^{IJ} e^J = 0 \,,
\nonumber\\
&& e^I = dx^J e_J{}^I\,, \qquad \omega^{IJ} = dx^K \omega_K{}^{IJ}\,,\qquad d\omega^{IJ} + \omega^{IK}\omega^{KJ} = \rho e^I e^J\,
\eeq
}
\!where, for the vielbein $e_I{}^J$ and its inverse $e^{IJ}$, we note the relations 
\beq
&& e_I{}^J = \eta^{IJ} + \frac{\rho x^I x^J}{\Omega(1+\Omega)}\,, \qquad e^{IJ} = \eta^{IJ} - \frac{\rho x^I x^J}{1+\Omega}\,,
\nonumber\\
&& e^{IK}e^{JK} = g^{IJ}\,,\quad e_K{}^I e^{K J} = \eta^{IJ}\,,\quad e_K{}^I e_K{}^J = g_{IJ}\,.
\eeq

The flat-index $so(d-1)$ covariant derivative on $E(A)dS_{d-1}$,  denoted as $D^I$, is given by 
{\small
\beq
&& D^I = e^{J I}D_J\,, \qquad D_I := \partial_{x^I} + \half \omega_I{}^{KL}M^{KL}\,,
\nonumber\\
&& D^I = \partial_{x^I} - \frac{\rho}{1+\Omega} x^I x\partial_x - \frac{\rho}{1+\Omega} x^J M^{IJ}\,,\quad [M^{IJ},M^{KL}]=\eta^{JK} M^{IL} + \hbox{3 terms}\,,\qquad 
\eeq
}
where $M^{IJ}$ are flat-frame spin operators of $so(d-1)$ algebra.

\noinbf{Derivative $\DD^I$ and spin operators $\MM^{IJ}$, $\BB^I$ in intrinsic coordinates}. Using the decomposition $\YY^\Ih = \{\YY^\bullet,\,\YY^I\}$, we solve the first constraint in \rf{25122026-man02-01} by introducing the intrinsic coordinates $x^I$,
\beq
\label{25122026-man02-30} && \YY^I = x^I\,, \qquad R^{-1} \YY^\bullet = \Omega \,, \qquad \Omega:= (1-\rho x^I x^I)^{1/2}\,.
\eeq
Then, using the decompositions $\DD^\Ih= \{\DD^I,\DD^\bullet\}$, $\MM^{\Ih\Jh}= \{\MM^{IJ},\MM^{\bullet I}\}$,  and $\BB^\Ih = \{\BB^I,\BB^\bullet\}$,  we eliminate the derivative $\DD^\bullet$ and the spin operators $\MM^{\bullet I}$, $\BB^\bullet$ via constraints \rf{25122026-man02-01},
\be
\label{25122026-man02-35} R^{-1} \, \BB^\bullet = - \frac{\rho}{\Omega} x^J \BB^J\,,\qquad R^{-1} \, \MM^{\bullet I} =  \frac{\rho}{\Omega} x^J \MM^{IJ}\,,\qquad R^{-1} \, \DD^\bullet = - \frac{\rho}{\Omega} x^J \DD^J\,.
\ee

The interrelations between the spin operators $\MM^{IJ}$, $\BB^I$ and the flat-frame spin operators $M^{IJ}$, $B^I$ are given in \rf{06122026-man-65}. Explicitly, we write
{\small
\beq
\label{26102026-35} \MM^{IJ} = M^{IJ}  + \frac{\rho x^Ix^K}{1+\Omega} M^{JK} - \frac{ \rho x^J x^K}{1 + \Omega } M^{IK}\,, \qquad \BB^I = B^I  - \frac{\rho x^I x^K}{1+\Omega}B^K\,.\qquad
\eeq
}
In terms of the intrinsic coordinates $x^I$ and the flat-frame spin operators $M^{IJ}$, the derivatives $\DD^I$, $\DD^\bullet$ take the form
\beq
&& \DD^I = \partial_{x^I} - \rho x^I x^K \partial_{x^K} - \frac{\rho }{1+\Omega} x^J M^{IJ}\,,\qquad
\frac{1}{R}\DD^\bullet = - \rho \Omega x^I\partial_{x^I}\,.
\eeq

\section{ \large Derivation of generic and shifted light-cone gauge generators from covariant constraints}\label{cov-constr}

Here we present an alternative derivation of light-cone gauge results in Secs.\ref{sec-02},\ref{sec-03} by using the (A)dS counterparts of the covariant equations proposed for field strengths in flat space in Refs. \cite{Bracken:1971rc,Siegel:1985xj}.

\noinbf{Embedding space covariant equations}. For $(A)dS_{d+1}$, we use embedding coordinates $Y_\emrmsm^\Ah$ and the respective covariant derivatives $D_\emrmsm^\Ah$,
{\small
\beq
\label{20122026-man02-01} Y_\emrmsm^\Ah Y_\emrmsm^\Ah = \rho^{-1}\,, \qquad [D_\emrmsm^\Ah,Y_\emrmsm^\Bh] = \theta^{\Ah\Bh}\,, \qquad J^{\Ah\Bh}  = Y_\emrmsm^\Ah D_\emrmsm^\Bh - Y_\emrmsm^\Bh D_\emrmsm^\Ah + M_\emrmsm^{\Ah\Bh}\,,
\eeq
}
$\theta^{\Ah\Bh}:=\eta^{\Ah\Bh}- \rho Y_\emrmsm^\Ah Y_\emrmsm^\Bh$. The generalization of the covariant equations in Ref.\cite{Bracken:1971rc,Siegel:1985xj} to the case of field strengths in $(A)dS_{d+1}$ is rather straightforward  and takes the form%
\footnote{Alternative generalization of equations \cite{Bracken:1971rc,Siegel:1985xj} by using dimensional reduction from flat space to (A)dS may be found in Ref.\cite{Biswas:2002nk}.}
{\small
\beq
\label{20122026-man02-04} && \hspace{-0.6cm} T = 0\,, \qquad T^\Ah = 0 \,, \qquad T^{\Ah\Bh} = 0\,,
\nonumber\\
&& T  :=  D_\emrmsm^\Ih D_\emrmsm^\Ih  +  \frac{\rho}{2} M_\emrmsm^{\Ah\Bh} M_\emrmsm^{\Ah\Bh} - \CC_2  \,, \hspace{1cm}  T^\Ah  :=  M_\emrmsm^{\Ah\Bh} D_\emrmsm^\Bh + B_\emrmsm^\Ah + c_\YTrmsm D_\emrmsm^\Ah \,,
\nonumber\\
&& T^{\Ah\Bh}:= [B_\emrmsm^\Ah,B_\emrmsm^\Bh] - \Big( \CC_2  - \rho\big( c_\YTrmsm(c_\YTrmsm+d) +
\frac{d(d-1)}{2} + \half M_\emrmsm^2 \big)\Big)M_\emrmsm^{\Ah\Bh} - \rho (M_\emrmsm^3)^{[\Ah|\Bh]}\,,\qquad
\nonumber\\
&& \hspace{1.2cm} M_\emrmsm^2  :=  M_\emrmsm^{\Ah\Bh} M_\emrmsm^{\Ah\Bh}\,,\qquad (M_\emrmsm^3)^{[\Ah|\Bh]}  :=   \half M_\emrmsm^{\Ah\Ch} M_\emrmsm^{\Ch\Eh} M_\emrmsm^{\Eh\Bh} - (\Ah\leftrightarrow \Bh)\,,
\eeq
}
where $c_\YTrmsm$ depends on spin labels of field strengths. The spin operators are $Y_\emrmsm$-transversal,
\beq
\label{20122026-man02-10} && Y_\emrmsm^\Bh M_\emrmsm^{\Ah\Bh}=0\,, \qquad Y_\emrmsm^\Ah B_\emrmsm^\Ah =0\,.
\eeq
We note that the necessity of the constraint $T^{\Ah\Bh}=0$ can be seen from the commutator
{\small
\beq
\label{20122026-man02-14} && {} [T^\Ah,T^\Bh]  =  (D_\emrmsm^\Bh - \rho Y_\emrmsm^\Bh) T_\emrmsm^\Ah - (D_\emrmsm^\Ah - \rho Y_\emrmsm^\Ah) T^\Bh
\nonumber\\
&& \hspace{1.5cm} +\,\, \rho Y_\emrmsm^A M_\emrmsm^{\Bh\Ch} T^\Ch - \rho Y_\emrmsm^B M_\emrmsm^{\Ah\Ch} T^\Ch  + T^{\Ah\Bh} - M_\emrmsm^{\Ah\Bh} T\,.
\eeq

\noinbf{Derivation of generic light-cone gauge formulation in Sec.~\ref{sec-02}}. $Y_\emrmsm^+$ is taken as the light-cone time and on the surface of initial data we impose the light-cone gauge
\beq
\label{20122026-man02-19} && M_\emrmsm^{+-} = 0 \,, \qquad M_\emrmsm^{+I}=0 \,, \qquad B_\emrmsm^+ = 0 \,, \qquad \hbox{for} \ \ Y_\emrmsm^+=0\,.
\eeq
Note that gauge \rf{20122026-man02-19} is consistent only for $Y_\emrmsm^+=0$.
We now demonstrate how the light-cone gauge generators $J^{-\Ih}$ \rf{04122026-man-30} and the basic equations for $\BB^\Ih$ \rf{04122026-man-46} are obtainable from constraints \rf{20122026-man02-04}. First, from $T^+=0$, we find $c_\YTrmsm=0$. Second, using the spin operators and derivatives in Tables VI,V corresponding to the shifted parametrization, we find that the constraints $T=0$ and $T^\Ih=0$ amount to the relations
{\small
\beq
\label{20122026-man02-24} && D_\emrmsm^- \approx \frac{1}{2\partial_{x^-}} \big(\CC_2 -  D_\emrmsm^\Ih D_\emrmsm^\Ih -  \frac{\rho}{2} M_\emrmsm^{\Ih\Jh} M_\emrmsm^{\Ih\Jh} + \rho J^{+-}\big)\,,
\\
&& M_\emrmsm^{-I} \approx \frac{1}{\partial_{x^-}}\big( M_\emrmsm^{I\Jh} D_\emrmsm^\Jh + B_\emrmsm^I\big)\,,\qquad M_\emrmsm^{-\bullet} \approx  \frac{1}{\partial_{x^-}}\big( M_\emrmsm^{\bullet\Jh} D_\emrmsm^\Jh + B_\emrmsm^\bullet\big)\,,
\eeq
}
where the sign $\approx$ indicates that we use \rf{20122026-man02-19}. Third, we note that, for $Y_\emrmsm^+=0$, one has the relations
\beq
\label{20122026-man02-29} Y_\emrmsm^\Ih Y_\emrmsm^\Ih \approx  \rho^{-1}\,, \qquad   Y_\emrmsm^\Jh M_\emrmsm^{\Ih\Jh}\approx 0\,, \quad Y_\emrmsm^\Ih B_\emrmsm^\Ih \approx  0 \,.\
\eeq
A comparison of \rf{20122026-man02-29} with \rf{04122026-man-40} implies that we can make the identifications
\beq
\label{20122026-man02-34} Y_\emrmsm^\Ih : \approx  \YY^\Ih\,, \qquad   M_\emrmsm^{\Ih\Jh} \approx  \MM^{\Ih\Jh}\,, \quad  B_\emrmsm^\Ih \approx  \BB^\Ih\,.
\eeq
where, in order to be in agreement with Tables V, VI, we introduce, in place of $x^-$ and $x^I$, new coordinates $\YY^-$ and $\YY^I$ by the relations $\YY^- = x^-$, $\YY^I = x^I$. Using Table V for the shifted parametrization, we find
\beq
\label{20122026-man02-39} && D_\emrmsm^\Ih \approx \DD^\Ih -  \rho \YY^\Ih N_{\YY^-}\,.
\eeq
Fourth, plugging \rf{20122026-man02-29}, \rf{20122026-man02-39} into \rf{20122026-man02-24}, we get
\beq
\label{20122026-man02-39x} && D_\emrmsm^- \approx \frac{1}{2\partial_{\YY^-}} \Big(\CC_2 -  \DD^\Ih \DD^\Ih -  \frac{\rho}{2} \MM^{\Ih\Jh} \MM^{\Ih\Jh} - \rho N_{\YY^-}(N_{\YY^-} + 2 -d)\Big)\,,
\nonumber\\
&& M_\emrmsm^{-\Ih} \approx \frac{1}{\partial_{\YY^-}}\big( \MM^{\Ih\Jh} \DD^\Jh + \BB^\Ih\big)\,,
\eeq
and then plugging \rf{20122026-man02-39}, \rf{20122026-man02-39x} into the expression for $J^{-\Ih}$ \rf{20122026-man02-01}, we obtain $J_0^{-\Ih}$ given in \rf{04122026-man-30}. Finally using
\beq
&& M_\emrmsm^2 \approx  \MM^{\Ih\Jh} \MM^{\Ih\Jh}\,,\qquad  (M_\emrmsm^3)^{[I|J]} \approx  (\MM^3)^{[\Ih|\Jh]} +  (d-2)\MM^{\Ih\Jh} \,,
\eeq
we find that equation $T^{\Ih\Jh}=0$ leads to the basic equation for the operator $\BB^\Ih$ \rf{04122026-man-46}.

\noinbf{Covariant equations of motion in Lorentz algebra frame}. Embedding space constraints \rf{20122026-man02-04} are straightforwardly represented in the frame of Lorentz $so(d,1)$ algebra
{\small
\beq
\label{20122026-man02-49}  && \hspace{-0.6cm} T= 0\,, \qquad T^A = 0 \,, \qquad T^{AB} = 0\,,
\nonumber\\
&& T : = \Box_{\(A)dSsm} + \frac{\rho}{2} M^2 -  \CC_2  = 0\,,\qquad T^{AB}: = M^{AB}D_\Lrmsm^B + B^A + c_\YTrmsm D_\Lrmsm^A = 0\,,
\nonumber\\
&& T^{AB} : = [B^A,B^B] - \Bigl( \CC_2 - \rho \big( c_\YTrmsm(c_\YTrmsm+d) +
\frac{d(d-1)}{2} + \half M^2\big) \Bigr)M^{AB} - \rho (M^3)^{[A|B]}\,,\qquad
\nonumber\\
&&  \hspace{1.2cm} \Box_{\(A)dSsm} = D_\Lrmsm^A D_\Lrmsm^A + \omega^{AAB}D_\Lrmsm^B\,,
\nonumber\\
&& \hspace{1.2cm} M^2  :=  M^{AB} M^{AB}\,,\qquad (M^3)^{[A|B]}  :=   \half M^{AC} M^{CE} M^{EB} - (A\leftrightarrow B)\,.
\eeq
}
The free-index covariant derivative $D_\Lrmsm^A$ with Lorentz algebra $so(d,1)$ connection on $(A)dS_{d+1}$ is given in Table IV.

\noinbf{Derivation of light-cone gauge formulation for shifted parametrization in Sec.~\ref{sec-03}, Table II}. As usual, $x^+$ is taken as the light-cone time. For arbitrary $x^+$, we impose the light-cone gauge
\beq
\label{20122026-man02-59} && M^{+-} = 0 \,,\qquad  M^{+I} = 0 \,,\qquad B^+ =0 \,,
\eeq
and demonstrate how the light-cone gauge shifted generators $P^-$, $J^{-I}$ in Table II and the basic equations for $B^I$ are obtainable from constraints \rf{20122026-man02-49}. First, from $T^+=0$, we find $c_\YTrmsm=0$. Second, using the derivatives $D_\Lrmsm^A$ in Table IV corresponding to the shifted parametrization, we find that the constraints $T=0$ and $T^I=0$ amount to the relations
{\small
\beq
\label{20122026-man02-64} && \partial_{x^+} = \frac{\Omega}{2\partial_{x^-}}\Big(\CC_2  - \Box_\extrm  - \frac{\rho}{2}M^{IJ}M^{IJ}\Big) + \rho x^I M^{-I}\,,
\nonumber\\
&& M^{-I} =  \frac{1}{\partial_{x^-}} \big(M^{IJ} D^J + B^I\big)  - \frac{\rho}{\Omega} x^- x^J M^{IJ}\,,
\eeq
}
\!where shifted $\Box_\extrm$ is given in Table II. Third, from Table III, we note the relation $P^- = \partial_{x^+}$, which, together with \rf{20122026-man02-64}, leads to shifted  $P^-$ in Table II. Fourth, plugging $\partial_{x^+}$ and $M^{-I}$ \rf{20122026-man02-64} into $J^{-I}$ given in Table III, we obtain light-cone gauge shifted $J^{-I}$ given in Table II. Finally, using $M^{AB}M^{AB} = M^{IJ}M^{IJ}$ and
{\small
\beq
&& \half M^{IB}M^{BC}M^{CJ}- (I\leftrightarrow J)  = \half M^{IK}M^{KL}M^{LJ} - (I\leftrightarrow J) +  (d-2) M^{IJ}\,,
\eeq
}
we find that the constraint $T^{IJ}=0$ amounts to the basic equations for operator $B^I$ in Table II.

\section{Tables}\label{sec-tables}

{\small
\noinbf{\bf Table III}.  Killing vectors of $(A)dS_{d+1}$ algebra with contributions formed by Lorentz algebra $so(d,1)$ spin operators $M^{AB}$ (KvMs). The KvMs are expressed in terms of intrinsic coordinates $x^+$, $x^-$, $x^I$, Lorentz algebra $so(d,1)$ spin operators $M^{AB}$, and flat-index covariant derivative $D^I$ with $so(d-1)$ algebra connection on $E(A)dS_{d-1}$. The Killing vectors are obtained from the KvMs by switching off the Lorentz algebra spin operators $M^{AB}$.
\begin{center}
\begin{tabular}{|l|l|l|}
\hline &&
\\[-2mm]
$\hspace{-0.1cm}$KvMs  $\hspace{-0.2cm}$ & \hbox{$(A)dS_2$ shifted parametrization of $(A)dS_{d+1}$}  &  \hbox{ $(A)dS_2$  warped parametrization of $(A)dS_{d+1}$}
\\[2mm]
\hline &&
\\[-2mm]
$P^+$ & $ \Omega \partial_{x^-} + \rho x^+ \big(\!-N_{x^-}\! + M^{+-}\big)\! + \frac{\rho}{2} x^+ x^+ P^-  $ & $ \partial_{x^-} + \rho x^+ \big(-N_{x^-} + M^{+-}\big) + \frac{\rho}{2} x^+ x^+ P^- $
\\[3mm]
\hline &&
\\[-2mm]
$P^I$  &
$  \begin{array}{l} \Omega e_I{}^J D^J + \rho x^J M^{IJ}
\\[7pt]
- \frac{\rho}{\Omega} x^- e_I{}^J M^{+J}  - \rho x^+ J^{-I} \end{array} $
&
$ \begin{array}{l} \Omega e_I{}^JD^J  + \frac{\rho}{\Omega} x^I N_{x^-}
+ \rho x^J M^{IJ}
\\[7pt]
- \rho x^- e_I{}^J M^{+J}  - \rho x^+ J^{-I}   \end{array} $
\\[5mm]
\hline &&
\\[-2mm]
$J^{+-} $  & $ - N_{x^-} + M^{+-} + x^+ P^- $ & $- N_{x^-} + M^{+-} + x^+ P^-$
\\[1mm]
\hline &&
\\[-2mm]
$J^{+I}$  & $ -   x^I\partial_{x^-} + e_I{}^J M^{+J}  + x^+ P^I + \frac{\rho}{2} x^+ x^+ J^{-I} $ & $ - \frac{1}{\Omega} x^I\partial_{x^-} + e_I{}^J M^{+J}  + x^+ P^I + \frac{\rho}{2} x^+ x^+ J^{-I} $
\\[2mm]
\hline &&
\\[-2mm]
$J^{IJ}$  & $ x^I \partial_{x^J} - x^J \partial_{x^I} + M^{IJ}$ & $  x^I \partial_{x^J} - x^J \partial_{x^I} + M^{IJ} $
\\[2mm]
\hline &&
\\[-2mm]
$P^-$  & $ \partial_{x^+}$ & $  \partial_{x^+} $
\\[2mm]
\hline &&
\\[-3mm]
$J^{-I}$ & $ x^- \big( e_I{}^J D^J + \frac{\rho}{\Omega} x^J M^{IJ}) -\frac{1}{\Omega} x^I P^-  $  & $\! x^- \big(\Omega e_I{}^J\! D^J\! +\! \frac{\rho}{\Omega} x^I N_{x^-}\! +\!  \rho x^J M^{IJ}\big)\! -\frac{1}{\Omega} x^I P^-   $
\\[5mm]
& $  + e_I{}^J\! \big(M^{-J}\! -\! \frac{\rho}{2\Omega^2} x^-x^- M^{+J}\big)\!  -\!  \frac{\rho}{\Omega^2} x^-\! x^I M^{+-} $  & $  + e_I{}^J\! \big(M^{-J}\! -\! \frac{\rho}{2} x^-\!x^- M^{+J}\big) \! -\!  \frac{\rho}{\Omega} x^- x^I M^{+-} $
\\[2mm]
\hline
 \multicolumn{3}{|c|}{}
\\[-1mm]
\multicolumn{3}{|l|}{ $ \hspace{1cm}
\begin{array}{l}
N_{x^-}:=x^-\partial_{x^-}\,,\qquad \Omega=(1-\rho x^Ix^I)^{1/2}\,, \quad e_I{}^J  = \eta^{IJ}+ \frac{\rho}{\Omega(1+\Omega)} x^I x^J\,,
\\[8pt]
D^I = \partial_{x^I} - \frac{\rho}{1+\Omega} x^I x^J\partial_{x^J} - \frac{\rho}{1+\Omega} x^J M^{IJ}\,,\qquad  M^{AB} = M^{+-}, M^{IJ}, M^{+I}\,, M^{-I}\,
\\[8pt]
{} [M^{AB},M^{CE}] = \eta^{BC} M^{AE} + 3 \ \hbox{terms}\,,\qquad \eta^{+-}=1\,, \quad\eta^{IJ} = \delta^{IJ}\,.
\\[-5pt]
\phantom{m}
\end{array} $}
\\
\hline
\end{tabular}
\end{center}
}

\newpage

{\small
\noinbf{Table IV}.  One-form of vielbein $e^A=dx^M e_M{}^A$, Lorentz connection $\omega^{AB}=dx^M\omega_M{}^{AB}$, flat-index Lorentz connection $\omega^{ABC}:=e^{MA}\omega_M{}^{BC}$ and flat-index Lorentz algebra $so(d,1)$ covariant derivative $D_\Lrmsm^A$, $D_\Lrmsm^A := e^{MA} D_M$, $D_M = \partial_{x^M} + \half \omega_M{}^{BC} M^{BC}$, where $M^{AB}= \{M^{+-}, M^{IJ}, M^{+I},M^{-I}\}$ are Lorentz algebra $so(d,1)$ spin operators, while $e^{MA}$ is the inverse vielbein, $e_M{}^A e^{M B} = \eta^{AB}$. We use $\Omega:=(1-\rho x^Ix^I)^{1/2}$.
\vspace{-20pt}
\begin{center}
\begin{tabular}{|l|l|}
\hline &
\\[-2mm]
\hbox{\hspace{0.3cm}$(A)dS_2$ shifted parametrization of $(A)dS_{d+1}$}  &  \hbox{$(A)dS_2$ warped parametrization of $(A)dS_{d+1}$}
\\[1mm]
\hline &
\\[-1mm]
$
\begin{array}{l}
e^+ = \Omega dx^+\,,\hspace{1cm} e^I = dx^I + \frac{\rho x^I xdx}{\Omega(1+\Omega)}\,,
\\[7pt]
e^- = dx^-  + \frac{\rho}{2\Omega} x^- x^- dx^+ + \frac{\rho}{\Omega^2} x^-x dx
\end{array}
$
&
$\begin{array}{l}
e^+ = \Omega dx^+\,, \quad e^I = dx^I + \frac{\rho x^I xdx}{\Omega(1+\Omega)}\,,
\nonumber\\[7pt]
e^- = \Omega \big(dx^-  + \half\, \rho x^- x^- dx^+\big)
\end{array}$
\\[5mm]
\hline &
\\[-1mm]
$
\begin{array}{l}
\omega^{-+} = \frac{\rho}{\Omega} x^- dx^+\,, \hspace{0.3cm} \omega^{I+} = \rho x^I dx^+\,,\quad
\\[7pt]
\omega^{I-} = \frac{\rho}{\Omega} x^I \big(dx^- + \frac{\rho}{2\Omega} x^- x^- dx^+ + \frac{\rho}{\Omega^2} x^- xdx \big)\,,
\\[7pt]
\omega^{IJ} = \frac{\rho}{1+\Omega} (x^I dx^J - x^J dx^I)
\end{array}
$
&
$\begin{array}{l}
\omega^{-+} = \rho x^- dx^+\,, \quad \omega^{I+} = \rho x^I dx^+\,,
\nonumber\\[7pt]
\omega^{I-} = \rho x^I (dx^- + \half\,\rho x^- x^- dx^+)\,,
\\[7pt]
\omega^{IJ} = \frac{\rho}{1+\Omega} (x^I dx^J - x^J dx^I)
\end{array}$
\\[9mm]
\hline &
\\[-2mm]
$
\begin{array}{l}
\omega^{+I-} = \frac{\rho x^I}{\Omega}\,, \quad \omega^{-I+} =  \frac{\rho x^I}{\Omega}\,, \quad \omega^{--+} = \frac{\rho x^-}{\Omega^2}\,,
\\[10pt]
\omega^{IJK} = \frac{\rho}{1+\Omega} ( \eta^{IK} x^J - \eta^{IJ} x^K )
\end{array}
$
&
$\begin{array}{l}
\omega^{+I-} = \frac{\rho x^I}{\Omega}\,, \quad \omega^{-I+} =  \frac{\rho x^I}{\Omega}\,, \quad \omega^{--+} = \frac{\rho x^-}{\Omega}\,,
\nonumber\\[10pt]
\omega^{IJK} = \frac{\rho}{1+\Omega} ( \eta^{IK} x^J - \eta^{IJ} x^K )
\end{array}$
\\[6mm]
\hline &
\\[-1mm]
$
\begin{array}{l}
D_\Lrmsm^+ = \partial_{x^-} - \frac{\rho}{\Omega} x^I M^{+I}\,,
\\[7pt]
D_\Lrmsm^- = \frac{1}{\Omega} (\partial_{x^+} - \frac{\rho}{2\Omega} x^- N_{x^-}\big)
\\[7pt]
\hspace{0.8cm} - \frac{\rho}{\Omega} x^I M^{-I} + \frac{\rho}{\Omega^2} x^- M^{+-}\,,
\\[7pt]
D_\Lrmsm^I = \partial_{x^I} - \frac{\rho}{1+\Omega} x^I x\partial_x - \frac{\rho}{\Omega} x^I N_{x^-}  - \frac{\rho}{1+\Omega} x^J M^{IJ}\hspace{-0.5cm}
\end{array}$
&
$\begin{array}{l}
D_\Lrmsm^+ = \frac{1}{\Omega}\partial_{x^-} - \frac{\rho}{\Omega} x^I M^{+I}\,,
\nonumber\\[7pt]
D_\Lrmsm^- = \frac{1}{\Omega} (\partial_{x^+} - \frac{\rho}{2} x^-x^- \partial_{x^-}\big)
\\[7pt]
\hspace{0.8cm} - \frac{\rho}{\Omega} x^I M^{-I} + \frac{\rho}{\Omega} x^- M^{+-}\,,
\\[7pt]
D_\Lrmsm^I = \partial_{x^I} - \frac{\rho}{1+\Omega} x^I x\partial_x - \frac{\rho}{1+\Omega} x^J M^{IJ}\hspace{-0.5cm}
\\[-1pt]
\phantom{m}
\end{array}$
\\
\hline
\end{tabular}
\end{center}
}

\newpage

{\small
\noinbf{\bf Table V}.  The embedding-space coordinates $Y_\emrmsm^\Ah$ and derivatives $D_\emrmsm^\Ah$ expressed in terms of the intrinsic coordinates $x^+$, $x^-$, $x^I$ and the flat-index Lorentz algebra $so(d,1)$ covariant derivatives $D_\Lrmsm^A$.
\vspace{-10pt}
\begin{center}
\begin{tabular}{|l|l|l|}
\hline &&
\\[-2mm]
$Y_\emrmsm^\Ah,  \hspace{-0.3cm}$ & \hbox{ $(A)dS_2$ shifted parametrization of $(A)dS_{d+1}$}  &  \hbox{  $(A)dS_2$  warped parametrization of $(A)dS_{d+1}$}
\\[1mm]
$\hspace{-0.1cm}D_\emrmsm^\Ah, D_\Lrmsm^A  \hspace{-0.2cm}$ & \hbox{\hspace{1.2cm} }  &  \hbox{\hspace{1.5cm}   }
\\[1mm]
\hline &&
\\[-1mm]
$ Y_\emrmsm^\Ah $ &
$
\begin{array}{l}
Y_\emrmsm^+ =  x^+ (\Omega- \frac{\rho}{2} x^+ x^-)\,, \quad   Y_\emrmsm^- =  x^-\,,
\\[7pt]
Y_\emrmsm^I = x^I\,, \qquad   \frac{1}{R} Y_\emrmsm^\bullet = \Omega - \rho x^+ x^-
\end{array}
$
&
$\begin{array}{l} Y_\emrmsm^+ = \Omega x^+ (1- \frac{\rho}{2} x^+ x^-)\,,\quad Y_\emrmsm^- = \Omega x^-\,,
\nonumber\\[7pt]
Y_\emrmsm^I = x^I\,, \qquad \frac{1}{R} Y_\emrmsm^\bullet = \Omega (1- \rho x^+ x^-)
\end{array}$
\\[5mm]
\hline &&
\\[-1mm]
$ D_\emrmsm^+ $  &  $   D_\Lrmsm^+ - \rho x^+ (\frac{1}{\Omega} x^- D_\Lrmsm^+ + x^I D_\Lrmsm^I) - \frac{\rho}{2} x^+ x^+ D_\emrmsm^- $ & $D_\Lrmsm^+ - \rho x^+ (x^- D_\Lrmsm^+ + x^I D_\Lrmsm^I) - \frac{\rho}{2} x^+ x^+ D_\emrmsm^- $
\\[1mm]
\hline &&
\\[-1mm]
$ D_\emrmsm^- $  & $  D_\Lrmsm^- - \frac{\rho}{\Omega} x^- x^I  D_\Lrmsm^I - \frac{\rho}{2\Omega^2} x^- x^- D_\Lrmsm^+  $ & $ D_\Lrmsm^- - \rho x^- x^I  D_\Lrmsm^I - \frac{\rho}{2} x^- x^- D_\Lrmsm^+ $
\\[1mm]
\hline &&
\\[-2mm]
$  D_\emrmsm^I  $  & $   e^{IJ} D_\Lrmsm^J $ & $ e^{IJ} D_\Lrmsm^J $
\\[2mm]
\hline &&
\\[-2mm]
$\frac{1}{R} D_\emrmsm^\bullet $  & $   - \rho (\frac{1}{\Omega} x^- D_\Lrmsm^+ + x^I D_\Lrmsm^I)  - \rho x^+ D_\emrmsm^- $ & $ - \rho (x^- D_\Lrmsm^+ + x^I D_\Lrmsm^I)  - \rho x^+ D_\emrmsm^- $
\\[5mm]
\hline &&
\\[-2mm]
$ D_\Lrmsm^+ $  & $   \partial_{x^-} - \frac{\rho}{\Omega} x^I M^{+I} $ & $ \frac{1}{\Omega}\partial_{x^-} - \frac{\rho}{\Omega} x^I M^{+I}  $
\\[5mm]
\hline &&
\\[-2mm]
$ D_\Lrmsm^- $  & $  \begin{array}{l}
\frac{1}{\Omega} \big(\partial_{x^+} - \frac{\rho}{2\Omega} x^- N_{x^-}\big)
\\[7pt]
\hspace{0.8cm} - \frac{\rho}{\Omega} x^I M^{-I} + \frac{\rho}{\Omega^2} x^- M^{+-}
\end{array} $ & $ \begin{array}{l}
\frac{1}{\Omega} \big(\partial_{x^+} - \frac{\rho}{2} x^-x^- \partial_{x^-}\big)
\\[7pt]
\hspace{0.8cm} - \frac{\rho}{\Omega} x^I M^{-I} + \frac{\rho}{\Omega} x^- M^{+-}
\\[-1pt]
\phantom{m}
\end{array}$
\\[5mm]
\hline &&
\\[-2mm]
$ D_\Lrmsm^I $  & $    \partial_{x^I} - \frac{\rho}{1+\Omega} x^I x^J\partial_{x^J} - \frac{\rho}{\Omega} x^I N_{x^-}  - \frac{\rho}{1+\Omega} x^J M^{IJ} \hspace{-0.1cm}$ & $  \partial_{x^I} - \frac{\rho}{1+\Omega} x^I x^J\partial_{x^J}    - \frac{\rho}{1+\Omega} x^J M^{IJ} $
\\[5mm]
\hline
 \multicolumn{3}{|c|}{}
\\[-1mm]
\multicolumn{3}{|l|}{ $ \hspace{1cm}
\begin{array}{l}
Y_\emrmsm^\Ah Y_\emrmsm^\Ah = \rho^{-1}\,, \qquad Y_\emrmsm^\Ah D_\emrmsm^\Ah = 0\,, \qquad  \Omega=(1-\rho x^Ix^I)^{1/2}\,, \quad e^{IJ} = \eta^{IJ} - \frac{\rho x^I x^J}{1+\Omega}\,,
\\[-5pt]
\phantom{m}
\end{array} $}
\\
\hline
\end{tabular}
\end{center}
}

\newpage

{\small
\noinbf{Table VI}.  The embedding-space spin operators  $B_\emrmsm^\Ah$ and $M_\emrmsm^{\Ah\Bh}$ expressed in terms of the respective flat-frame Lorentz algebra $so(d,1)$ spin operators $B^A$ and  $M^{AB}$. One has the constraints $Y_\emrmsm^A B_\emrmsm^\Ah=0$, $Y_\emrmsm^\Bh M_\emrmsm^{\Ah\Bh}=0$ and the commutators
\\[6pt]
$[M_\emrmsm^{\Ah\Bh}, M_\emrmsm^{\Ch\Eh}] = \theta^{\Bh\Ch} M_\emrmsm^{\Ah\Eh} + \hbox{3 terms}$, \ $[M_\emrmsm^{\Ah\Bh}, B_\emrmsm^\Ch] = \theta^{\Bh\Ch} B_\emrmsm^\Ah - \theta^{\Ah\Ch} B_\emrmsm^\Bh$, \qquad $\theta^{\Ah\Bh} := \eta^{\Ah\Bh} - \rho Y_\emrmsm ^\Ah Y_\emrmsm^\Bh$,
\\ [6pt]
$[M^{AB}, M^{CE}] = \eta^{BC} M^{AE} + \hbox{3 terms}$, \ $[M^{AB}, B^C] = \eta^{BC} B^A - \eta^{AC} B^B$.
\vspace{-9pt}
\begin{center}
\begin{tabular}{|l|l|l|}
\hline &&
\\[-2mm]
$B_\emrmsm^\Ah \hspace{-0.3cm}$ & \hbox{$(A)dS_2$ shifted parametrization of $(A)dS_{d+1}$ }  &  \hbox{ $(A)dS_2$ warped parametrization of $(A)dS_{d+1}$}
\\[2mm]
$M_\emrmsm^{\Ah\Bh} \hspace{-0.3cm}$ & \hbox{\hspace{2cm} }  &  \hbox{\hspace{2.4cm}  }
\\[1mm]
\hline &&
\\[-1mm]
$B_\emrmsm^+$ & $ B^+ - \rho x^+ (\frac{1}{\Omega} x^- B^+ + x^I B^I) - \frac{\rho}{2} x^+ x^+ B_\emrmsm^-  $ & $ B^+ - \rho x^+ (x^- B^+ + x^I B^I) - \frac{\rho}{2} x^+ x^+ B_\emrmsm^- $
\\[2mm]
\hline &&
\\[-1mm]
$ B_\emrmsm^- $  &  $  B^- - \frac{\rho}{\Omega} x^- x^I  B^I - \frac{\rho}{2\Omega^2} x^- x^- B^+ $ & $  B^- - \rho x^- x^I  B^I - \frac{\rho}{2} x^- x^- B^+ $
\\[1mm]
\hline &&
\\[-1mm]
$ B_\emrmsm^I $  & $ e^{IJ} B^J  $ & $ e^{IJ} B^J $
\\[1mm]
\hline &&
\\[-2mm]
$ \frac{1}{R} B_\emrmsm^\bullet $  & $ - \rho (\frac{1}{\Omega} x^- B^+ + x^I B^I)  - \rho x^+ B_\emrmsm^- $ & $ - \rho (x^- B^+ + x^I B^I)  - \rho x^+ B_\emrmsm^- $
\\[2mm]
\hline &&
\\[-2mm]
$ M_\emrmsm^{+-} $  & $  M^{+-} - \frac{\rho}{\Omega} x^- x^IM^{+I} + x^+ \frac{1}{R} M_\emrmsm^{\bullet -} $ & $  M^{+-} - \rho x^- x^IM^{+I} + x^+ \frac{1}{R} M_\emrmsm^{\bullet -} $
\\[2mm]
\hline &&
\\[-2mm]
$  M_\emrmsm^{+I} $  &
$\begin{array}{l}
e^{IJ} M^{+J} - \rho x^+ e^{IJ}\big(\frac{1}{\Omega} x^- M^{+J} + x^K M^{KJ}\big)
\\[7pt]
-\frac{\rho}{2} x^+ x^+ M_\emrmsm^{-I}
\end{array}$
&
$ \begin{array}{l}
e^{IJ} M^{+J} - \rho x^+ e^{IJ}\big( x^- M^{+J} + x^K M^{KJ}\big)
\\[7pt]
-\frac{\rho}{2} x^+ x^+ M_\emrmsm^{-I}
\end{array}$
\\[5mm]
\hline &&
\\[-3mm]
$ \frac{1}{R} M_\emrmsm^{\bullet +}  $ & $
\begin{array}{l}
\rho x^I M^{+I} + \rho x^+\big(M^{+-}  - \frac{\rho}{\Omega} x^- x^I  M^{+I}\big)
\\[7pt]
+ \frac{\rho}{2} x^+ x^+ \frac{1}{R} M_\emrmsm^{\bullet -}
\end{array}
$  &
$\begin{array}{l}
\rho x^I M^{+I} + \rho x^+\big(M^{+-}  - \rho x^- x^I  M^{+I}\big)
\\[7pt]
+ \frac{\rho}{2} x^+ x^+ \frac{1}{R} M_\emrmsm^{\bullet -}
\end{array}$
\\[2mm]
\hline &&
\\[-2mm]
$  \frac{1}{R} M_\emrmsm^{\bullet I} $  & $  -\rho e^{IJ}\big( \frac{1}{\Omega} x^- M^{+J} + x^K M^{KJ}\big) - \rho x^+ M_\emrmsm^{-I} $ & $ -\rho e^{IJ}\big( x^- M^{+J} + x^K M^{KJ}\big) - \rho x^+ M_\emrmsm^{-I} $
\\[2mm]
\hline &&
\\[-2mm]
$ M_\emrmsm^{IJ} $  & $  e^{IK} e^{JL} M^{KL} $ & $  e^{IK} e^{JL} M^{KL} $
\\[2mm]
\hline &&
\\[-2mm]
$  M_\emrmsm^{-I} $  & $ e^{IJ}\Big(M^{-J} - \frac{\rho}{2\Omega^2} x^-x^- M^{+J}\Big) + \frac{\rho}{\Omega} x^- x^JM^{IJ} $ & $  e^{IJ}\Big(M^{-J} - \frac{\rho}{2} x^-x^- M^{+J}\Big) + \rho x^- x^JM^{IJ} $
\\[2mm]
\hline &&
\\[-2mm]
$ \frac{1}{R} M_\emrmsm^{\bullet -} $  & $  -\frac{\rho}{\Omega} x^- M^{+-} + \frac{\rho^2}{2\Omega^2} x^-x^- x^I M^{+I} + \rho x^I M^{-I} $ & $  -\rho x^- M^{+-} + \frac{\rho^2}{2} x^-x^- x^I M^{+I} + \rho x^I M^{-I} $
\\[5mm]
\hline
 \multicolumn{3}{|c|}{}
\\[-1mm]
\multicolumn{3}{|l|}{ $ \hspace{1cm}
\begin{array}{l}
\Omega=(1-\rho x^Ix^I)^{1/2}\,, \quad e^{IJ} = \eta^{IJ} - \frac{\rho x^I x^J}{1+\Omega}\,, \quad M^{AB} = M^{+-}, M^{IJ}, M^{+I}\,, M^{-I}\,
\\[-5pt]
\phantom{m}
\end{array} $}
\\
\hline
\end{tabular}
\end{center}
}


\newpage


\small
\begin{thebibliography}{100}



\parskip=-5pt

\bibitem{Dirac:1949cp}
P.~A.~M.~Dirac,
Rev. Mod. Phys. \textbf{21} (1949), 392-399


\bibitem{Goddard:1973qh}
P.~Goddard, J.~Goldstone, C.~Rebbi and C.~B.~Thorn,
Nucl. Phys. B \textbf{56} (1973), 109-135



\bibitem{Kaku:1974zz}
M.~Kaku and K.~Kikkawa,
Phys. Rev. D \textbf{10} (1974), 1110
doi:10.1103/PhysRevD.10.1110


\bibitem{Green:1984fu}
M.~B.~Green and J.~H.~Schwarz,
Nucl. Phys. B \textbf{243} (1984), 475-536

\bibitem{Siegel:1986zi}
W.~Siegel and B.~Zwiebach,
Nucl. Phys. B \textbf{282} (1987), 125-141


\bibitem{Hata:1985zu}
H.~Hata, K.~Itoh, T.~Kugo, H.~Kunitomo and K.~Ogawa,
Phys.\ Lett.\ B {\bf 172}, 186 (1986).



\bibitem{Bengtsson:1983pd}
A.~K.~H.~Bengtsson, I.~Bengtsson and L.~Brink,
Nucl. Phys. B \textbf{227} (1983), 31-40



\bibitem{Thorn:2019dnr}
C.~B.~Thorn,
Phys. Rev. D \textbf{101} (2020) no.4, 046017
[arXiv:1912.00069 [hep-th]].



\bibitem{Metsaev:1999ui}
R.~R.~Metsaev,
Nucl. Phys. B \textbf{563} (1999), 295-348
[arXiv:hep-th/9906217 [hep-th]].


\bibitem{Metsaev:2003cu}
R.~R.~Metsaev,
Phys. Lett. B \textbf{590} (2004), 95-104
[arXiv:hep-th/0312297 [hep-th]].



\bibitem{Giombi:2017cqn}
S.~Giombi, R.~Roiban and A.~A.~Tseytlin,
Nucl. Phys. B \textbf{922} (2017), 499-527
[arXiv:1706.00756].




\bibitem{Vasiliev:1990en}
M.~A.~Vasiliev,
Phys. Lett. B \textbf{243} (1990), 378-382



\bibitem{Vasiliev:2003ev}
M.~A.~Vasiliev,
Phys. Lett. B \textbf{567} (2003), 139-151
[arXiv:hep-th/0304049 [hep-th]].











\bibitem{Didenko:2025xca}
V.~E.~Didenko and I.~S.~Faliakhov,
Phys. Rev. D \textbf{112} (2025) no.10, 106010
[arXiv:2509.01477].


\bibitem{Faliakhov:2026yum}
I.~S.~Faliakhov,
JHEP \textbf{09} (2026), 008
doi:10.1007/JHEP09(2026)008
[arXiv:2606.04626 [hep-th]].


\bibitem{Korybut:2025vdn}
A.~V.~Korybut,
Eur. Phys. J. C \textbf{85} (2025) no.8, 885
[arXiv:2505.13125 [hep-th]].

\bibitem{Batyaev:2026aaw}
D.~A.~Batyaev and A.~Korybut, V.,
[arXiv:2608.08062 [hep-th]].



\bibitem{Gelfond:2025alv}
O.~A.~Gelfond and M.~A.~Vasiliev,
Phys. Lett. B \textbf{871} (2025), 139969
[arXiv:2509.22852 [hep-th]].


\bibitem{Didenko:2023txr}
V.~E.~Didenko and A.~V.~Korybut,
Phys. Rev. D \textbf{110} (2024) no.2, 026007
[arXiv:2312.11096]


\bibitem{Didenko:2021vdb}
V.~E.~Didenko and A.~V.~Korybut,
JHEP \textbf{01} (2022), 125
[arXiv:2110.02256 [hep-th]].




\bibitem{Serrani:2026azw}
M.~Serrani and E.~Skvortsov,
[arXiv:2604.24873 [hep-th]].

\bibitem{Skvortsov:2026ofl}
E.~Skvortsov and R.~Van Dongen,
JHEP \textbf{10} (2026), 120
[arXiv:2605.30276 [hep-th]].



\bibitem{Cho:2026mjp}
M.~Cho, E.~Joung, T.~Oh and T.~Tran,
[arXiv:2605.27956 [hep-th]].



\bibitem{Boulanger:2026wle}
N.~Boulanger, Y.~Herfray, L.~Mason and N.~Parrini,
[arXiv:2606.19173 [hep-th]].



\bibitem{Pan:2026rzy}
S.~Pan and D.~Ponomarev,
[arXiv:2612.16845 [hep-th]].


\bibitem{Povarnin:2026vdw}
M.~A.~Povarnin,
[arXiv:2610.26704 [hep-th]].






\bibitem{Bengtsson:1990un}
  A.~K.~H.~Bengtsson,
  Nucl.\ Phys.\ B {\bf 333}, 407 (1990).


\bibitem{Buchbinder:2001bs}
  I.L.Buchbinder, A.Pashnev, M.Tsulaia,
  Phys.\ Lett.\  B {\bf 523}, 338 (2001)
  [arXiv:hep-th/0109067].


\bibitem{Metsaev:2026tym}
R.~R.~Metsaev,
Nucl. Phys. B \textbf{1031} (2026), 117666
[arXiv:2607.02495 [hep-th]].









\bibitem{Alkalaev:2009vm}
  K.~B.~Alkalaev and M.~Grigoriev,
  Nucl.\ Phys.\ B {\bf 835}, 197 (2010)  [arXiv:0910.2690 [hep-th]].




\bibitem{Bekaert:2023uve}
X.~Bekaert, N.~Boulanger, Y.~Goncharov and M.~Grigoriev,
J. Math. Phys. \textbf{65} (2024) no.4, 042301








\bibitem{Metsaev:2018xip}
R.~R.~Metsaev,
Nucl. Phys. B \textbf{936} (2018), 320-351
[arXiv:1807.07542 [hep-th]].


\bibitem{Kozaki:2025jrj}
J.~Kozaki, J.~Lang and Y.~Neiman,
JHEP \textbf{05} (2026), 128
[arXiv:2510.22532 [hep-th]].


\bibitem{Kozaki:2026rdc}
J.~Kozaki and Y.~Neiman,
[arXiv:2606.17380 [hep-th]].








\bibitem{Skvortsov:2018uru}
E.~Skvortsov,
JHEP \textbf{06} (2019), 058
[arXiv:1811.12333 [hep-th]].



\bibitem{deMelloKoch:2026csf}
R.~de Mello Koch, A.~Ghosh, M.~Kim and A.~Rudra,
[arXiv:2604.27425 [hep-th]].

\bibitem{deMelloKoch:2024aqh}
R.~de Mello Koch, P.~Roy and H.~J.~R.~Van Zyl,
JHEP \textbf{09} (2024), 195
[arXiv:2408.06089 [hep-th]].


\bibitem{deMelloKoch:2024juz}
R.~de Mello Koch, G.~Kemp and H.~J.~R.~Van Zyl,
JHEP \textbf{04} (2024), 079
[arXiv:2403.07606 [hep-th]].



\bibitem{Mitra:2025vtd}
A.~Mitra, D.~Mukherjee and T.~Tran,
Phys. Rev. D \textbf{113} (2026) no.10, 106012
[arXiv:2511.20818]






\bibitem{Lang:2026inn}
J.~Lang and Y.~Neiman,
JHEP \textbf{12} (2026), 152
[arXiv:2608.29594 [hep-th]].


\bibitem{Gelfond:2026hrq}
O.~A.~Gelfond and M.~A.~Vasiliev,
[arXiv:2610.34475 [hep-th]].





\bibitem{Tran:2026dvc}
T.~Tran,
[arXiv:2612.32617 [hep-th]].




\bibitem{Malherbe:2025qex}
S.~Malherbe, P.~Pergola, C.~Sleight and M.~Taronna,
JHEP \textbf{11} (2026), 228
[arXiv:2511.09501].




\bibitem{Bengtsson:1986ys}
A.~K.~H.~Bengtsson,
Phys. Lett. B \textbf{182} (1986), 321-325

\bibitem{Pashnev:1989gm}
A.~I.~Pashnev,
Theor. Math. Phys. \textbf{78} (1989), 272-277


\bibitem{Francia:2002pt}
D.~Francia and A.~Sagnotti,
Class. Quant. Grav. \textbf{20} (2003), S473-S486
[arXiv:hep-th/0212185].


\bibitem{Sagnotti:2003qa}
A.~Sagnotti and M.~Tsulaia,
Nucl. Phys. B \textbf{682} (2004), 83-116
[arXiv:hep-th/0311257 [hep-th]].


\bibitem{Sorokin:2008tf}
D.~P.~Sorokin and M.~A.~Vasiliev,
Nucl. Phys. B \textbf{809} (2009), 110-157
[arXiv:0807.0206 [hep-th]].


\bibitem{Sorokin:2018djm}
D.~Sorokin and M.~Tsulaia,
Nucl. Phys. B \textbf{929} (2018), 216-242
[arXiv:1801.04615 [hep-th]].



\bibitem{Francia:2016weg}
D.~Francia, G.~L.~Monaco and K.~Mkrtchyan,
JHEP \textbf{04} (2017), 068
[arXiv:1611.00292 [hep-th]].







\bibitem{Konstein:1989ij}
S.~E.~Konstein and M.~A.~Vasiliev,
Nucl. Phys. B \textbf{331} (1990), 475-499



\bibitem{Metsaev:1991nb}
  R.~R.~Metsaev,
  Mod.\ Phys.\ Lett.\ A {\bf 6}, 2411 (1991).



\bibitem{Skvortsov:2018jea}
  E.~D.~Skvortsov, T.~Tran, M.~Tsulaia,
  Phys.\ Rev.\ Lett.\  {\bf 121}, no. 3, 031601 (2018)
  [arXiv:1805.00048]


\bibitem{Skvortsov:2020wtf}
E.~Skvortsov, T.~Tran and M.~Tsulaia,
Phys. Rev. D \textbf{101} (2020) no.10, 106001
[arXiv:2002.08487].






\bibitem{Zinoviev:2001dt}
Y.~M.~Zinoviev,
[arXiv:hep-th/0108192 [hep-th]].


\bibitem{Zinoviev:2008ze}
Y.~M.~Zinoviev,
Nucl. Phys. B \textbf{808} (2009), 185-204
[arXiv:0808.1778 [hep-th]].


\bibitem{Ponomarev:2010st}
D.~S.~Ponomarev and M.~A.~Vasiliev,
Nucl. Phys. B \textbf{839} (2010), 466-498
[arXiv:1001.0062 [hep-th]].


\bibitem{Metsaev:2009hp}
R.~R.~Metsaev,
Phys. Lett. B \textbf{682} (2010), 455-461
[arXiv:0907.2207 [hep-th]].





\bibitem{Buchbinder:2005ua}
I.~L.~Buchbinder and V.~A.~Krykhtin,
Nucl. Phys. B \textbf{727} (2005), 537-563
[arXiv:hep-th/0505092].


\bibitem{Buchbinder:2006ge}
I.~Buchbinder, V.~Krykhtin, P.Lavrov,
Nucl. Phys. B \textbf{762} (2007), 344-376
[arXiv:hep-th/0608005].




\bibitem{Buchbinder:2026oou}
E.~I.~Buchbinder, A.~J.~Fegebank and S.~M.~Kuzenko,
[arXiv:2604.19155 [hep-th]].
















\bibitem{Deser:2001xr}
S.~Deser and A.~Waldron,
Phys. Lett. B \textbf{513} (2001), 137-141
[arXiv:hep-th/0105181 [hep-th]].


\bibitem{Skvortsov:2006at}
E.D.Skvortsov and M.A.Vasiliev,
Nucl. Phys. B \textbf{756} (2006), 117-147
[arXiv:hep-th/0601095].



\bibitem{Metsaev:2022ndg}
R.~R.~Metsaev,
Phys. Lett. B \textbf{839} (2023), 137790
[arXiv:2212.14728 [hep-th]].

\bibitem{Buchbinder:2026cmo}
I.~L.~Buchbinder, S.~A.~Fedoruk and V.~A.~Krykhtin,
Eur. Phys. J. C \textbf{86} (2026) no.5, 544


\bibitem{Basile:2022mif}
T.~Basile, S.~Dhasmana and E.~Skvortsov,
JHEP \textbf{05} (2023), 136
[arXiv:2212.06226 [hep-th]].






\bibitem{Joung:2015jza}
  E.~Joung and K.~Mkrtchyan,
  JHEP {\bf 1601}, 003 (2016)
  [arXiv:1508.07332 [hep-th]].



\bibitem{Brust:2016zns}
C.~Brust and K.~Hinterbichler,
JHEP \textbf{02} (2017), 086
[arXiv:1610.08510 [hep-th]].




\bibitem{Anninos:2025mje}
D.~Anninos, C.~Baracco, V.~Letsios, G.~Silva,
Class. Quant. Grav. \textbf{43} (2026) no.20, 205005

\bibitem{Anninos:2026hia}
D.~Anninos, C.~Baracco, V.~A.~Letsios and B.~M{\"u}hlmann,
JHEP \textbf{07} (2026), 178
[arXiv:2602.19812]








\bibitem{Joung:2012rv}
E.~Joung, L.~Lopez and M.~Taronna,
JHEP \textbf{07} (2012), 041
[arXiv:1203.6578 [hep-th]].


\bibitem{Joung:2019wwf}
E.~Joung, K.~Mkrtchyan and G.~Poghosyan,
JHEP \textbf{07} (2019), 116
[arXiv:1904.05915 [hep-th]].

\bibitem{Boulanger:2012dx}
N.~Boulanger, D.~Ponomarev and E.~D.~Skvortsov,
JHEP \textbf{05} (2013), 008
[arXiv:1211.6979 [hep-th]].

\bibitem{Zinoviev:2025tpx}
Y.~M.~Zinoviev,
JHEP \textbf{10} (2025), 132
[arXiv:2507.05744 [hep-th]].









\bibitem{Schuster:2013pta}
P.~Schuster and N.~Toro,
JHEP \textbf{10} (2013), 061
[arXiv:1302.3225 [hep-th]].



\bibitem{Schuster:2014hca}
  P.~Schuster and N.~Toro,
  Phys.\ Rev.\ D {\bf 91}, 025023 (2015)
  [arXiv:1404.0675 [hep-th]].



\bibitem{Najafizadeh:2015uxa}
  X.Bekaert, M.Najafizadeh, M.R.Setare,
  Phys.\ Lett.\ B {\bf 760}, 320 (2016)
  [arXiv:1506.00973 [hep-th]].














\bibitem{Bekaert:2006py}
X.~Bekaert and N.~Boulanger,
SciPost Phys.Lect.Notes \textbf{30} (2021), 1
[arXiv:hep-th/0611263].



\bibitem{Bekaert:2017khg}
X.~Bekaert and E.~Skvortsov,
Int. J. Mod. Phys. A \textbf{32} (2017) no.23n24, 1730019
[arXiv:1708.01030].










\bibitem{Schuster:2023xqa}
P.~Schuster, N.~Toro and K.~Zhou,
JHEP \textbf{04} (2023), 010
[arXiv:2303.04816 [hep-th]].


\bibitem{Schuster:2023jgc}
P.~Schuster and N.~Toro,
Phys. Rev. D \textbf{109} (2024) no.9, 096008
[arXiv:2308.16218 [hep-th]].



\bibitem{Kundu:2025mzm}
S.~Kundu, A.~Russo, P.~Schuster and N.~Toro,
JHEP \textbf{11} (2025), 125
[arXiv:2505.14770 [hep-th]].





\bibitem{Metsaev:2017cuz}
R.~R.~Metsaev,
JHEP \textbf{11} (2017), 197
[arXiv:1709.08596 [hep-th]].


\bibitem{Bekaert:2017xin}
X.~Bekaert, J.~Mourad and M.~Najafizadeh,
JHEP \textbf{11} (2017), 113
[arXiv:1710.05788 [hep-th]].


\bibitem{Rivelles:2018tpt}
V.~O.~Rivelles,
``A Gauge Field Theory for Continuous Spin Tachyons,''
arXiv:1807.01812 [hep-th].



\bibitem{Metsaev:2018moa}
R.~R.~Metsaev,
JHEP \textbf{12} (2018), 055
[arXiv:1809.09075 [hep-th]].



\bibitem{Metsaev:2025qkr}
R.~R.~Metsaev,
JHEP \textbf{09} (2025), 002
[arXiv:2505.02817 [hep-th]].


\bibitem{Metsaev:2025wcv}
R.~R.~Metsaev,
JHEP \textbf{03} (2026), 061
[arXiv:2510.05011 [hep-th]].









\bibitem{Metsaev:2016lhs}
R.~R.~Metsaev,
Phys. Lett. B \textbf{767} (2017), 458-464
[arXiv:1610.00657 [hep-th]].


\bibitem{Metsaev:2017ytk}
R.~R.~Metsaev,
Phys. Lett. B \textbf{773} (2017), 135-141
[arXiv:1703.05780 [hep-th]].


\bibitem{Khabarov:2017lth}
M.~V.~Khabarov and Y.~M.~Zinoviev,
Nucl. Phys. B \textbf{928} (2018), 182-216
[arXiv:1711.08223 [hep-th]]




\bibitem{Metsaev:2019opn}
R.~R.~Metsaev,
Phys. Lett. B \textbf{793} (2019), 134-140
[arXiv:1903.10495 [hep-th]].



\bibitem{Metsaev:2025nbm}
R.~R.~Metsaev,
Phys. Lett. B \textbf{868} (2025), 139778
[arXiv:2507.05194 [hep-th]].









\bibitem{Metsaev:2017myp}
R.~R.~Metsaev,
J. Phys. A \textbf{51} (2018) no.21, 215401
[arXiv:1711.11007 [hep-th]].

\bibitem{Alkalaev:2017hvj}
K.~B.~Alkalaev and M.~A.~Grigoriev,
JHEP \textbf{03} (2018), 030
[arXiv:1712.02317 [hep-th]].

\bibitem{Metsaev:2021zdg}
R.~R.~Metsaev,
Phys. Lett. B \textbf{820} (2021), 136497
[arXiv:2105.11281 [hep-th]].


\bibitem{Golubtsova:2025eei}
A.~A.~Golubtsova and M.~A.~Podoinitsyn,
Nucl. Phys. B \textbf{1027} (2026), 117462
[arXiv:2508.06140].







\bibitem{Bengtsson:2013vra}
A.~K.~H.~Bengtsson,
JHEP \textbf{10} (2013), 108
[arXiv:1303.3799 [hep-th]].



\bibitem{Metsaev:2018lth}
R.~R.~Metsaev,
Phys. Lett. B \textbf{781} (2018), 568-573
[arXiv:1803.08421 [hep-th]].



\bibitem{Buchbinder:2018yoo}
I.~L.~Buchbinder, V.~Krykhtin and H.~Takata,
Phys. Lett. B \textbf{785} (2018), 315-319
[arXiv:1806.01640].


\bibitem{Buchbinder:2020nxn}
I.L.Buchbinder, S.Fedoruk, A.Isaev, V.Krykhtin,
Nucl.Phys.B\textbf{958}(2020), 115114,
arXiv:2005.07085



\bibitem{Burdik:2019tzg}
{\v{C}}.~Burd{\'\i}k, V.~K.~Pandey and A.~Reshetnyak,
Int. J. Mod. Phys. A \textbf{35} (2020) no.26, 2050154





\bibitem{Buchbinder:2024jpt}
I. Buchbinder, S. Fedoruk, A. Isaev and V. Krykhtin,
Eur. Phys. J. Plus \textbf{139} (2024) no.7, 621



\bibitem{Buchbinder:2024vli}
I. Buchbinder, S. Fedoruk, A. Isaev, M. Podoinitsyn,
Phys. Lett. B \textbf{861} (2025), 139226
[









\bibitem{Buchbinder:2025gsr}
I.~L.~Buchbinder and S.~A.~Fedoruk,
Nucl. Phys. B \textbf{1019} (2025), 117135
[arXiv:2507.18524 [hep-th]]










\bibitem{Astrakhantsev:2026mby}
L.~Astrakhantsev, A.~Golubtsova, M.~Podoinitsyn,
Phys. Rev. D \textbf{114} (2026) no.8, 085025




\bibitem{Lyakhovich:1996we}
S.~Lyakhovich, A.~Segal and A.~Sharapov,
Phys. Rev. D \textbf{54} (1996), 5223-5238
[hep-th/9603174]

\bibitem{Lyakhovich:2025inf}
S.~L.~Lyakhovich and I.~A.~Retuntsev,
Russ. Phys. J. \textbf{68} (2025) no.9, 1503-1511








\bibitem{Font:2013hia}
A.~Font, F.~Quevedo and S.~Theisen,
Fortsch. Phys. \textbf{62} (2014), 975-980
[arXiv:1302.4771 [hep-th]].


\bibitem{Alabbasi:2026kbf}
A.~Alabbasi and F.~Quevedo,
[arXiv:2610.00745 [hep-th]].








\bibitem{Basile:2026ntj}
T.~Basile, X.~Bekaert, F.~Figueroa and E.~Skvortsov,
[arXiv:2606.28245 [hep-th]].








\bibitem{Metsaev:2019dqt}
R.~R.~Metsaev,
JHEP \textbf{08} (2019), 130
[arXiv:1905.11357 [hep-th]].

\bibitem{Metsaev:2019aig}
R.~R.~Metsaev,
JHEP \textbf{11} (2019), 084
[arXiv:1909.05241 [hep-th]].






\bibitem{Buchbinder:2024pjm}
I.~Buchbinder, E.~Ivanov and N.~Zaigraev,
JHEP \textbf{08} (2024), 120
[arXiv:2404.19016 [hep-th]].



\bibitem{Zaigraev:2026jvu}
N.~Zaigraev,
JHEP \textbf{09} (2026), 181
[arXiv:2605.27206 [hep-th]].


\bibitem{Zaigraev:2026xzr}
N.~Zaigraev,
JHEP \textbf{09} (2026), 074
[arXiv:2606.05370 [hep-th]].


\bibitem{Zaigraev:2026vxf}
N.~Zaigraev,
[arXiv:2610.31652 [hep-th]].


\bibitem{Ivanov:2026jdx}
E.~Ivanov and N.~Zaigraev,
[arXiv:2610.40274 [hep-th]].


\bibitem{Buchbinder:2025yef}
E.~I.~Buchbinder, S.~M.~Kuzenko and I.~B.~Samsonov,
JHEP \textbf{02} (2026), 122
[arXiv:2509.06604].






\bibitem{Bracken:1971rc}
A.~J.~Bracken,
Lett. Nuovo Cim. \textbf{2S2} (1971), 574-576


\bibitem{Siegel:1985xj}
W.~Siegel,
Nucl. Phys. B \textbf{263} (1986), 93-104


\bibitem{Biswas:2002nk}
T.~Biswas and W.~Siegel,
JHEP \textbf{07} (2002), 005
[arXiv:hep-th/0203115 [hep-th]].





\end{thebibliography}
\end{document}